\documentclass[aps,reprint,superscriptaddress,nofootinbib,nolongbibliography]{revtex4-2}

\usepackage{amsmath,amssymb,bm,mathtools}
\usepackage{xcolor}
\usepackage{microtype}
\usepackage[hidelinks]{hyperref}

\newcommand{\xb}{\bar x}
\newcommand{\dd}{\mathrm d}

\newcommand{\prlheading}[1]{\par\medskip\noindent\textit{#1.---}}

\makeatletter
\AtBeginDocument{\let\bibinfo@X@title\@gobble}
\makeatother

\begin{document}

\title{Next-to-next-to-leading-order QCD Calculation of the $\gamma^*\gamma^*\to\pi^0$ 
transition form factor} 

\author{Wen Chen}
\email{chenwenphy@gmail.com}
\affiliation{Center for Fundamental Physics, School of Mechanics and Physics, 
Anhui University of Science and Technology, Huainan, Anhui 232001, China\vspace{0.2cm}}
 
\author{Feng Feng}
\email{f.feng@outlook.com}
\affiliation{China University of Mining and Technology,
Beijing 100083, China\vspace{0.2cm}}
\affiliation{Institute of High Energy Physics, Chinese Academy of Sciences,
Beijing 100049, China\vspace{0.2cm}}
 
\author{Yu Jia}
\email{yjia@m.scnu.edu.cn}
\affiliation{State Key Laboratory of Nuclear Physics and Technology,
Institute of Quantum Matter, South China Normal University,
Guangzhou 510006, China\vspace{0.2cm}}
\affiliation{Guangdong Basic Research Center of Excellence for Structure and
Fundamental Interactions of Matter, Guangdong Provincial Key Laboratory of
Nuclear Science, Guangzhou 510006, China\vspace{0.2cm}}

\author{Guang Tang}
\email{tangg@ihep.ac.cn}
\affiliation{Institute of High Energy Physics, Chinese Academy of Sciences,
Beijing 100049, China\vspace{0.2cm}}
\affiliation{School of Physical Sciences, University of Chinese Academy of
Sciences, Beijing 100049, China\vspace{0.2cm}}
\date{\today}

\begin{abstract}
We present the first next-to-next-to-leading-order (NNLO) QCD calculation of the doubly virtual $\gamma^*\gamma^*\to\pi^0$ transition form factor at leading twist. Employing the Kr\"ankl--Manashov scheme for a consistent treatment of $\gamma_5$ in dimensional regularization, we derive the infrared-finite two-loop hard-scattering kernel in fully analytic form and convert it to the $\overline{\mathrm{MS}}$ scheme. As stringent consistency checks, we recover the established NNLO correction for the singly virtual $\gamma\gamma^*\to\pi^0$ form factor and reproduce the NNLO result for the polarized Bjorken sum rule in the symmetric limit $Q_1^2=Q_2^2$. Convoluted with state-of-the-art lattice QCD pion distribution amplitudes, our predictions yield good agreement with experimental data in the singly virtual case and with lattice determinations in the doubly virtual regime. We find that the NNLO corrections are consistently negative and become increasingly significant as the average of $Q_1^2$ and $Q_2^2$ decreases. As a key phenomenological application, we provide the most precise perturbative QCD determination to date of the pion-pole contribution to the hadronic light-by-light scattering component of the muon anomalous magnetic moment.
\end{abstract}

\maketitle

\prlheading{\color{blue} Introduction}
The $\gamma^*\gamma^{(*)}\to\pi^0$ transition form factors (TFFs) constitute prototypical hard exclusive observables in QCD, providing a pristine window into the internal structure of the pion. In the doubly on-shell limit, the TFF uniquely determines the $\pi^0\to\gamma\gamma$ decay width, representing the classic manifestation of the Adler-Bell-Jackiw chiral anomaly~\cite{Adler:1969gk,Bell:1969ts}. Conversely, in the asymptotic regime where one or both photons are highly virtual, asymptotic freedom permits a rigorous treatment within the collinear factorization framework~\cite{Lepage:1979zb,Lepage:1980fj,LepageBrodsky1979PRL,EfremovRadyushkin1980TMP,EfremovRadyushkin1980,DuncanMueller1980PLB,DuncanMueller1980PRD} (for a classical review, see Ref.~\cite{ChernyakZhitnitsky1984}), establishing these processes as an ideal testing ground for perturbative QCD (pQCD) in hard exclusive reactions.

Over the past few decades, the singly virtual pion TFF has been extensively measured across a broad range of photon virtualities by the {\tt CELLO}~\cite{CELLO:1991TFF}, {\tt CLEO}~\cite{CLEO:1998TFF}, {\tt BaBar}~\cite{BaBar:2009mc}, {\tt Belle}~\cite{Belle:2012wwz}, and {\tt BESIII}~\cite{BESIII:2025PionTFF} collaborations. In contrast, the doubly virtual TFF has thus far eluded direct measurement. Nevertheless, the {\tt BESIII} experiment~\cite{BESIII:2020FuturePhysics} plans to probe the $\gamma^*\gamma^*\to\pi^0$ TFF, while the forthcoming {\tt Belle~II} facility~\cite{BelleII:2018jsg} is uniquely poised to access the pion TFF in the large virtuality regime.

Beyond probing the pion's internal structure, both the singly and doubly virtual pion TFFs enter directly 
into the hadronic light-by-light (HLbL) contribution to the muon anomalous magnetic moment, $a_\mu=(g-2)_\mu/2$, through the dispersive pion-pole contribution~\cite{Aoyama:2020ynm,Hoferichter:2018dispersive}. A precise determination of the $\gamma^*\gamma^{(*)}\to\pi^0$ TFFs is therefore indispensable for pinning down this contribution. While the low-$Q^2$ region is already well constrained by experimental data and 
lattice QCD~\cite{Lin:2025PionPole}, the high-$Q^2$ regime of the doubly virtual TFF remains poorly determined, owing to the scarcity of both precise measurements and high-precision theoretical predictions.

Within the framework of collinear factorization, the doubly virtual pion TFF factorizes into the convolution of a perturbatively calculable hard-scattering coefficient function with the leading-twist pion light-cone distribution amplitude (DA). 
The leading-order (LO) predictions for the singly and doubly virtual $\gamma^*\gamma^{(*)}\to\pi^0$ TFFs were established in the late 1970s, marking the seminal application of pQCD to hard exclusive processes~\cite{Lepage:1980fj}. Within a few years, the next-to-leading-order (NLO) QCD corrections were subsequently derived~\cite{delAguila:1981nk,Braaten:1982yp,Kadantseva:1985kb}~\footnote{We note that for the singly virtual pion TFF,
radiative and higher-twist corrections have been investigated within light-cone sum rules~\cite{Wang:2017PionPhoton,Shen:2019PhotonHigherTwist}
as well as the $k_T$-factorization framework~\cite{Nandi:2007KT,Li:2009PionKT,Li:2014JointResummation,Chai:2025MesonFormFactors}.}. More recently, the next-to-next-to-leading-order (NNLO) QCD corrections to the singly virtual pion TFF were obtained analytically by two independent groups~\cite{Braun:2021grd,Gao:2021iqq}.  However, the presence of an additional kinematic scale renders the NNLO calculation of the doubly virtual TFF substantially more challenging; while Meli\'c et al.~\cite{Melic:2002ij} obtained partial NNLO results using the conformal operator product expansion (OPE), the complete correction has remained unknown to date.

In this paper, we present the first analytical derivation of the two-loop hard-scattering kernel for the doubly virtual pion TFF, advancing the theoretical precision from NLO to NNLO and ending a stagnation of more than four decades. The NNLO radiative corrections are negative and numerically more significant at lower average photon virtualities.
Our results yield a state-of-the-art prediction for the $\gamma^*\gamma^*\to\pi^0$ TFF at large $Q^2$, 
in good agreement with recent lattice QCD simulations by {\tt Mainz}~\cite{Gerardin:2019vio}, 
{\tt ETMC}~\cite{Alexandrou:2023PionTFF}, and {\tt BMW}~\cite{Gerardin:2025PseudoscalarTFF}. 
With NNLO predictions now available for both the singly and doubly virtual pion TFFs, 
we also obtain the most accurate perturbative QCD determination to date of the $a_\mu^{\pi^0\text{-pole}}$.

\prlheading{\color{blue} Collinear factorization at leading twist}
We consider the process $\gamma^*(q_1)\gamma^*(q_2)\to\pi^0(p)$ with $p=q_1+q_2$. 
In the spacelike regime, $q_i^2=-Q_i^2<0$ ($i=1,2$), 
and we work in the massless pion limit, $p^2=0$. 
In the isospin-symmetric limit, the neutral pion's flavor wave function reads $\pi^0=(u\bar{u}-d\bar{d})/\sqrt{2}$. The $\gamma^*\gamma^*\to\pi^0$ TFF is defined through the correlation function
\begin{align}
 \mathcal T^{\mu\nu}(q_1,p)
 &\equiv \int\!\dd^4y\,e^{-iq_1\cdot y}
 \langle\pi^0(p)|T\{j_{\rm em}^\mu(y)j_{\rm em}^\nu(0)\}|0\rangle
 \nonumber\\
 &=i\epsilon^{\mu\nu\xi\eta}q_{1\xi}p_{\eta}
 F(Q_1^2,Q_2^2),
\label{eq:tff-definition}
\end{align}
where the electromagnetic current is $j_{\rm em}^\mu=\sum_q e_q\bar q\gamma^\mu q$, with $e_q$ denoting the quark charge in units of the positron charge. Bose symmetry implies $F(Q_1^2,Q_2^2)=F(Q_2^2,Q_1^2)$.

When at least one photon is highly virtual, i.e., $Q_i^2\gg \Lambda_{\rm QCD}^2$, 
the doubly virtual pion TFF admits a leading-twist collinear factorization in perturbative QCD~\cite{Lepage:1980fj}
\begin{align}
 F(Q_1^2,Q_2^2)
 &=\frac{f_\pi}{\sqrt2}(e_u^2-e_d^2)
 \int_0^1\!\dd x\,\phi_\pi(x,\mu_F)
 \nonumber\\
 &\times {\mathcal T_H}(x,Q_1^2,Q_2^2;\mu_R,\mu_F),
\label{eq:factorization}
\end{align}
with $e_u=2/3$ and $e_d=-1/3$. Here, $\mathcal T_H$ denotes the perturbatively calculable 
hard-scattering kernel, $\phi_\pi$ the leading-twist 
pion distribution amplitude, and $\mu_R$ and $\mu_F$ the renormalization and factorization scales, respectively.
 
The scale dependence of the pion DA is governed by the
Efremov--Radyushkin--Brodsky--Lepage (ERBL) equation~\cite{Lepage:1980fj}:
\begin{equation}
 \mu_F\frac{\dd}{\dd\mu_F}\phi_\pi(x,\mu_F)
 =\int_0^1\!\dd y\,V(x,y;\alpha_s(\mu_F))\,\phi_\pi(y,\mu_F),
\label{eq:da-evolution}
\end{equation}
where $V(x,y;\alpha_s)$ is the ERBL evolution kernel.

The hard-scattering kernel admits a perturbative expansion in the strong coupling constant:
\begin{align}
{\mathcal T_H}(x,Q_1^2,Q_2^2) &=\frac{1}{\overline{Q}^2} \bigg[T_H^{(0)}+\frac{\alpha_s(\mu_R)}{\pi}\, T_H^{(1)} 
\nonumber\\
& + 
       \left(\frac{\alpha_s(\mu_R)}{\pi}\right)^2 T_H^{(2)}+\mathcal{O}(\alpha_s^3)\bigg],
\label{eq:hard-expansion}
\end{align}
where $\overline{Q}^2=(Q_1^2+Q_2^2)/2$.

The LO hard-scattering kernel reads~\cite{Diehl:2001xe}
\begin{align}
T_H^{(0)}&=\frac{2\overline{Q}^{\,4}}
 {(\xb Q_1^2+xQ_2^2)(xQ_1^2+\xb Q_2^2)},
 \label{eq:tree-kernel}
\end{align}
where $\xb=1-x$. The kernel satisfies the exchange symmetry $T_H(x,Q_1^2,Q_2^2)=T_H(\xb,Q_2^2,Q_1^2)$.

The singly virtual and symmetric limits are of particular benchmark interest. 
The tree-level hard-scattering kernels in these limits read
\begin{align}
& T_H^{(0)}\Big\vert_{Q_2^2=0}=\frac{1}{2x\xb},
\qquad T_H^{(0)}\Big\vert_{Q_1^2=Q_2^2}=2.
\end{align}

\begin{figure}
\centering
\includegraphics[width=0.45\textwidth]{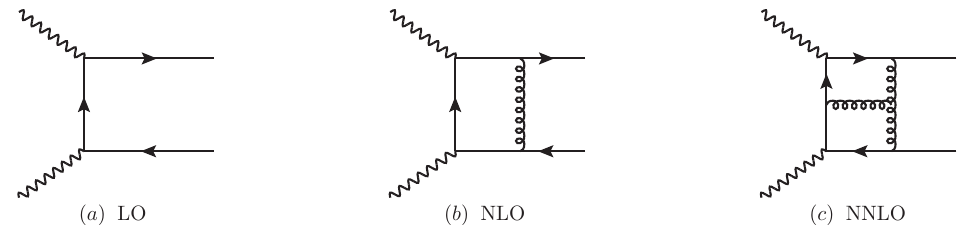}
\caption{Representative Feynman diagrams contributing to the $\gamma^*\gamma^*\to \pi^0$ transition form factor 
through NNLO in $\alpha_s$.}
\label{Double:virtual:pion:FF:Diagrams}
\end{figure}

\prlheading{\color{blue} Outline of perturbative matching}
Since $\mathcal{T}_H$ is insensitive to long-distance dynamics, the physical pion can be replaced in the perturbative matching by a free, massless, collinear, color-singlet, iso-nonsinglet $q\bar{q}$ pair. The light-cone OPE then implies that the correlation function in Eq.~\eqref{eq:tff-definition}, corresponding to the partonic process $\gamma^*(q_1)\gamma^*(q_2)\to q(x p)\bar{q}(\bar x p)$ with all Dirac spinor indices kept open, obeys the factorization formula
\begin{equation}
 \bigl[\mathcal T^{\mu\nu}\bigr]^\alpha{}_{\beta}(x)
 =\bigl[(\mathcal T_H)^{\mu\nu}\bigr]^\rho{}_{\sigma}(u)
  \mathop{\otimes}_{u}
  \Phi^{\alpha\sigma}{}_{\rho\beta}(u,x),
\label{eq:km-hadronic-matching}
\end{equation}
where $\Phi^{\alpha\sigma}{}_{\rho\beta}$ is the DA of a free $q\bar{q}$ pair defined in Eq.~\eqref{app:eq:km-lcda-definition} of Appendix~\ref{app:km-da-renormalization}; $\alpha,\beta$ are the external spinor indices of the $q\bar{q}$ pair, and $\rho,\sigma$ those of the light-ray operator. The symbol $\otimes_u$ denotes convolution over $u\in[0,1]$. The hard function $(\mathcal T_H)^{\mu\nu}$ is then extracted order by order in $\alpha_s$ from the perturbative calculations of $\mathcal T^{\mu\nu}$ and $\Phi$.

Beyond tree level, the covariant projector technique is ill suited for $\gamma^*\gamma^{(*)}\to\pi^0$, because Dirac traces containing a single $\gamma_5$ are ambiguous in dimensional regularization (DR)~\cite{Larin:1993tq}. While the previous NNLO calculation resolved 
this issue through evanescent-operator mixing~\cite{Gao:2021iqq}, 
we adopt the Kr\"ankl--Manashov (KM) scheme~\cite{KraenklManashov2011}, 
which provides a consistent prescription for $\gamma_5$ in dimensional regularization.

The renormalized DA is related to the bare one by
\begin{equation}
 \Phi^{\alpha\sigma}{}_{\rho\beta}(u,x)
 =(\mathcal Z_{\mathrm{KM}})^{\lambda\sigma}{}_{\rho\eta}(u,y)
  \mathop{\otimes}_{y}
  \Phi_{\rm B}^{\alpha\eta}{}_{\lambda\beta}(y,x),
 \label{eq:km-da-renormalization}
\end{equation}
where the renormalization factor $\mathcal{Z}_{\mathrm{KM}}$ admits the perturbative expansion
\begin{equation}
\mathcal Z_{\mathrm{KM}}
 =\mathcal Z_{\rm KM}^{(0)}
  +\frac{\alpha_s}{\pi}\,\mathcal Z_{\rm KM}^{(1)}
  +\Bigl(\frac{\alpha_s}{\pi}\Bigr)^{\!2}\mathcal Z_{\rm KM}^{(2)}
  +\mathcal O(\alpha_s^3).
\end{equation}

For massless collinear on-shell quarks, the scaleless loop integrals of the bare DA vanish in DR, so that
$\Phi_{\rm B}^{\alpha\sigma}{}_{\rho\beta}(u,x)
=\delta(u-x)\delta^\alpha{}_{\rho}\delta^\sigma{}_{\beta}$.
Substituting this into Eq.~\eqref{eq:km-da-renormalization} identifies the renormalized DA for a free $q\bar{q}$ pair with the renormalization factor,
\begin{equation}
 \Phi^{\alpha\sigma}{}_{\rho\beta}(u,x)
 =(\mathcal Z_{\mathrm{KM}})^{\alpha\sigma}{}_{\rho\beta}(u,x),
\label{eq:km-onshell-da}
\end{equation}
with the ultraviolet (UV) poles identified with the corresponding infrared (IR) poles.
In this work (see Appendix~\ref{app:km-da-renormalization}), 
$\mathcal{Z}_{\mathrm{KM}}$ is determined by isolating the UV poles in dimensional regularization, 
with off-shell external quarks regulating the IR divergences.

Inserting the perturbative results for $\mathcal{T}^{\mu\nu}$ and the $q\bar{q}$ DA from Eq.~\eqref{eq:km-onshell-da} into Eq.~\eqref{eq:km-hadronic-matching}, we extract the hard function order by order in $\alpha_s$. Suppressing spinor indices, the matching relations through NNLO read
\begin{subequations}
\begin{align}
 (T_H^{(0)})^{\mu\nu}
 &=(\mathcal{T}^{(0)})^{\mu\nu},
\\
(T_H^{(1)})^{\mu\nu} &=(\mathcal{T}^{(1)})^{\mu\nu}
 -(T_H^{(0)})^{\mu\nu}\otimes\mathcal Z_{\rm KM}^{(1)},
\\
 (T_H^{(2)})^{\mu\nu} & = (\mathcal{T}^{(2)})^{\mu\nu}
 -(T_H^{(1)})^{\mu\nu}\otimes\mathcal Z_{\rm KM}^{(1)}
\nonumber\\
 &-(T_H^{(0)})^{\mu\nu}\otimes\mathcal Z_{\rm KM}^{(2)}.
\end{align}
\label{eq:matching-orders}
\end{subequations}
Here $\otimes$ denotes convolutions over momentum fractions together with spinor-index contractions in $d=4-2\epsilon$ dimensions. After collinear subtraction, the spinor indices of the IR-finite hard function are contracted with $\!\not\!p\gamma_5/4$ in four dimensions to project onto the leading-twist pion structure, yielding the desired hard-scattering kernel:
\begin{equation}
\frac{1}{4}
 \bigl[(\mathcal T_H)^{\mu\nu}(x)\bigr]^\rho{}_{\sigma}
 (\!\not\!p\gamma_5)^\sigma{}_{\rho}=i\epsilon^{\mu\nu\eta\lambda}q_{1\eta}p_\lambda
 \,\mathcal T_H(x).
\end{equation}
Details of the perturbative matching are given in Appendix~\ref{app:km-matching}.

\prlheading{\color{blue} Description of the calculation} 
For the partonic process $\gamma^*(q_1)\gamma^*(q_2)\to q(x p)\bar q(\bar x p)$, we generate Feynman diagrams with \texttt{QGRAF}~\cite{Nogueira:1993QGRAF} and construct amplitudes in Feynman gauge using \texttt{HepLib}~\cite{Feng:2021kha}, 
which handles Dirac and color algebra in $d=4-2\epsilon$ dimensions. Representative diagrams are shown in Fig.~\ref{Double:virtual:pion:FF:Diagrams}; 128 diagrams contribute at NNLO. External spinor 
indices are kept open throughout.

Loop integrals are decomposed by partial fractions with \texttt{Apart}~\cite{Feng:2012iq} and reduced via integration-by-parts identities~\cite{Chetyrkin:1981qh,Tkachov:1981wb} using \texttt{FIRE}~\cite{Smirnov:2019qkx}. This yields 43 independent two-loop master integrals (MIs), evaluated via the differential-equation method~\cite{Kotikov:1990kg,Remiddi:1997ny,Gehrmann:1999as} as implemented in \texttt{AmpRed}~\cite{Chen:2025AmpRed,Chen:2025AmpRedContinuation}, with analytic results cross-checked numerically using \texttt{AMFlow}~\cite{Liu:2022chg}. UV divergences in the QCD amplitudes are removed by 
$\overline{\rm MS}$ renormalization of the strong coupling.

For the perturbative computation of the DA of a free, massless, color-singlet, iso-nonsinglet $q\bar{q}$ pair with off-shell external quarks, we use \texttt{QGRAF}~\cite{Nogueira:1993QGRAF}, \texttt{HepLib}~\cite{Feng:2021kha}, and in-house code to generate Feynman diagrams and the corresponding amplitudes in $R_\xi$ gauge. Reduction is performed with \texttt{Apart}~\cite{Feng:2012iq} and \texttt{Kira}~\cite{Lange:2025Kira3}. 90 two-loop diagrams reduce to 72 MIs. These MIs
are evaluated using \texttt{AmpRed}~\cite{Chen:2025AmpRed,Chen:2025AmpRedContinuation}, which implements the parametric representation and is particularly well suited for nonlocal matrix elements containing $+$-momentum-conserving $\delta$-functions. 
The perturbative calculation of the $q\bar{q}$-pair DA through NNLO in the KM scheme is detailed in Appendix~\ref{app:km-da-renormalization}.

The convolution integrals in the collinear subtraction of Eq.~\eqref{eq:matching-orders} 
are evaluated analytically with \texttt{PolyLogTools}~\cite{Duhr:2019PolyLogTools}.

Because lattice predictions for the pion DA are typically quoted in the conventional $\overline{\mathrm{MS}}$ scheme, 
we convert the hard-scattering kernel from KM to $\overline{\mathrm{MS}}$ through NNLO. 
The finite conversion factor is determined by comparing the renormalized DAs in the two schemes, subject to the requirement that the double-virtual TFF be scheme independent through NNLO. Details are given in Appendix~\ref{app:km-ms-conversion}.

\prlheading{\color{blue} Higher-order corrections to the hard-scattering kernel}
For simplicity we set $\mu_F=\mu_R\equiv\mu$, 
and introduce the dimensionless asymmetry variable $\omega=(Q_1^2-Q_2^2)/(Q_1^2+Q_2^2)$. 
At NLO in $\alpha_s$, the $\overline{\mathrm{MS}}$ coefficient function reads
\begin{align}
T_{H,\overline{\mathrm{MS}}}^{(1)}
&=T_{H,\mathrm{KM}}^{(1)}+\frac{3C_F}{4(\omega^2-z^2)}
\Bigl[(1+\omega)\ln(1+\omega)
\nonumber\\
&+(1-\omega)\ln(1-\omega)-(1+z)\ln(1+z)
\nonumber\\
&-(1-z)\ln(1-z)\Bigr]
\nonumber\\
&=\frac{C_F}{4(1-z)}\bigg\{-\frac{9}{2}+\frac{3}{2}
\Bigl(\ln(1-z)-L_{\overline{Q}}\Bigr)
\label{eq:nlo-msbar-result}
\\
&+\frac{1-\omega}{2\omega(\omega-z)}\ln\frac{1-z}{1-\omega}
\Big[(z-1-2\omega)
\nonumber\\
&\qquad\times\Bigl(\ln[(1-z)(1-\omega)]-2L_{\overline{Q}}\Bigr)
+2+6\omega-2z\Big]\bigg\}
\nonumber\\
&+(z\to-z,\omega\to\omega)+(z\to z,\omega\to-\omega)\nonumber \\
&+(z\to-z,\omega\to-\omega),
\nonumber
\end{align}
where $z=(2x-1)\omega$, $L_{\overline{Q}}=\ln(\mu^2/\overline{Q}^2)$, and $C_F=(N_c^2-1)/(2N_c)=4/3$ for $N_c=3$. 
Our NLO coefficient function in the $\overline{\mathrm{MS}}$ scheme reproduces Ref.~\cite{Braaten:1982yp}.
Taking the limits $\omega\to\pm1$ and $\omega\to0$, we obtain
\begin{subequations}
\label{eq:nlo-msbar-limits}
\begin{align}
&T^{(1)}_{H,\overline{\mathrm{MS}}}(x)\bigg\vert_{\omega\to\pm1}
=T^{(1)}_{H,\mathrm{KM}}(x)\bigg\vert_{\omega\to\pm1}
-\frac{3C_F}{8}\left[\frac{\ln x}{\bar x}+\frac{\ln\bar x}{x}\right]
\nonumber\\
&\quad=\frac{C_F}{8}\Biggl\{\frac{1}{x}\Biggl[-9+\ln^2x-\ln\bar x
-(3+2\ln x)\bigl(L_{\overline{Q}}-\ln2\bigr)\Biggr]\nonumber\\
&\quad\qquad+(x\to1-x)\Biggr\},
\label{eq:nlo-msbar-single}
\\
&T^{(1)}_{H,\overline{\mathrm{MS}}}(x)\bigg\vert_{\omega\to0}
=T^{(1)}_{H,\mathrm{KM}}(x)\bigg\vert_{\omega\to0}
+\frac{3C_F}{4}=-\frac{3}{2}C_F.
\label{eq:nlo-msbar-symmetric}
\end{align}
\end{subequations}
Notably, the NLO coefficient function in the symmetric limit 
is independent of both $x$ and $\mu$.

At NNLO, all IR poles cancel after collinear subtraction, yielding a finite two-loop coefficient function
and providing a nontrivial check of leading-twist collinear factorization. The $\mu$-dependence of $T_H^{(2)}$ is fixed by renormalization-group invariance and ERBL evolution. 

In the singly virtual limit $\omega\to\pm1$, our KM-scheme result differs slightly from the evanescent-operator-mixing prescription~\cite{Gao:2021iqq}; after conversion to $\overline{\rm MS}$, it exactly reproduces Refs.~\cite{Braun:2021grd,Gao:2021iqq}.
 
In the symmetric limit $\omega\to 0$, the two-loop coefficient function simplifies to
\begin{equation}
\left.T^{(2)}_{H,\overline{\mathrm{MS}}}(x)\right|_{\omega\to0}
=\left.T^{(2)}_{H,\mathrm{KM}}(x)\right|_{\omega\to0}+\frac{5}{12}
=-\frac{9}{2}L_{\overline Q}-\frac{43}{6},
\label{eq:two-loop-symmetric}
\end{equation}
which is again independent of $x$.

The full expression of $T_H^{(2)}$ for generic $\omega$ is too lengthy to be presented here and is provided in an ancillary file.

\begin{samepage}
\prlheading{\color{blue} NNLO predictions in Gegenbauer expansion}
The leading-twist pion DA is expanded in Gegenbauer polynomials:
\begin{subequations}
\begin{align}
\phi_\pi(x,\mu) &=\sum_{n=0,2,\ldots}a_n(\mu)\,\psi_n(x),
\\
\psi_n(x)&=6x(1-x)C_n^{(3/2)}(2x-1),
\end{align}
\label{eq:pheno-gegenbauer}
\end{subequations}
\end{samepage}
with $a_0=1$, where odd moments vanish by $C$-invariance.

Inserting Eq.~\eqref{eq:pheno-gegenbauer} into
Eq.~\eqref{eq:factorization}, the convolution integral reduces to an
algebraic sum:
\begin{align}
\overline{Q}^2 F(Q_1^2,Q_2^2)
 &=\frac{f_\pi}{3\sqrt2}
 \sum_{n=0,2,\ldots}a_n(\mu)
 \nonumber\\
 &\times\sum_{k=0}^{2}
 \left(\frac{\alpha_s(\mu)}{\pi}\right)^k c_n^{(k)}(\overline{Q}^2,\omega),
\label{eq:pheno-master}
\\
\intertext{where}
c_n^{(k)}(\overline{Q}^2,\omega)
 &=\int_0^1\dd x\,\psi_n(x)\,T_H^{(k)}(x,\overline{Q}^2,\omega).
\label{eq:pheno-projections}
\end{align}

For $n=0,2,4,6$, the coefficients $c_n^{(k)}(\overline{Q}^2,\omega)$
at different orders of $\alpha_s$ are decomposed as
\begin{align}
\sum_{k=0}^{2}\left(\frac{\alpha_s}{\pi}\right)^k c_n^{(k)}
 &=c_n^{(0)}
 +\frac{\alpha_s}{\pi}\bigl(d_{n,1}L_{\overline{Q}}+d_{n,0}\bigr)
\label{eq:pheno-moment-logs}
\\
&+\left(\frac{\alpha_s}{\pi}\right)^2
\bigl(f_{n,2}L_{\overline{Q}}^2+f_{n,1}L_{\overline{Q}}+f_{n,0}\bigr).
\nonumber
\end{align}

\begin{table}[htbp]
\caption{Components of the coefficients $c_n^{(k)}$ for $n=0,2,4,6$ through
NNLO in $\alpha_s$ in the $\overline{\mathrm{MS}}$ scheme, as defined
in Eq.~\eqref{eq:pheno-moment-logs}, evaluated in the singly virtual
limit $\omega=\pm 1$.}
\label{tab:pheno-moment-coefficients}
\centering
\small
\setlength{\tabcolsep}{5pt}
\begin{tabular}{c rrr rrr}
\hline\hline
 & $c_n^{(0)}$ & $d_{n,0}$ & $d_{n,1}$
 & $f_{n,2}$ & $f_{n,1}$ & $f_{n,0}$\\
\hline
$a_0$ & 3 & -5 & 0 & 0 & -11.1982 & -23.8170\\
$a_2$ & 3 & 1.2091 & 4.1667 & 7.5810 & 16.7796 & -7.0866\\
$a_4$ & 3 & 7.4471 & 6.0667 & 12.9591 & 48.7473 & 34.1453\\
$a_6$ & 3 & 12.6759 & 7.3357 & 17.2215 & 79.3964 & 83.9727\\
\hline\hline
\end{tabular}
\end{table}

Table~\ref{tab:pheno-moment-coefficients} lists the
$\overline{\mathrm{MS}}$ coefficients $c_n^{(k)}$ at tree, one-, and
two-loop order in the singly virtual limit $\omega=\pm 1$. The
corresponding results for $\omega=1/4$, $1/2$, and $3/4$ are
collected in Appendix~\ref{app:msbar-results}.

In the asymptotic limit $Q_i^2\to \infty$, only the $a_0$ term in
Eq.~\eqref{eq:pheno-gegenbauer} survives in the pion DA. The analytic
expression for $c_0^{(2)}(\omega)$ at generic $\omega$ is given in
Eq.~\eqref{app:eq:msbar-asym-compact}. For the singly virtual pion TFF
($\omega=\pm 1$), we obtain the following prediction in the asymptotic
limit:
\begin{align}
& Q^2 F_{\overline{\mathrm{MS}}}^{\rm asy}(Q^2,0)
 =\sqrt2 f_\pi
 \Biggl\{1-\frac53\frac{\alpha_s}{\pi}
 -\left(\frac{\alpha_s}{\pi}\right)^2\Biggl[
 \frac{35\pi^2+48\zeta_3}{108}
\nonumber\\
 &\times\ln\frac{\mu^2}{Q^2}
 +\frac{60+1645\pi^2+18\pi^4+3900\zeta_3}{2160}
 \Biggr]+\mathcal O(\alpha_s^3)\Biggr\},
\label{eq:pheno-asymptotic}
\end{align}
which exactly reproduces the corresponding result of
Ref.~\cite{Gao:2021iqq}.

In the symmetric limit, the leading-twist $\gamma^*\gamma^*\to \pi^0$ TFF through NNLO is particularly simple,
\begin{equation}
\begin{aligned}
& Q^2 F^{\overline{\rm MS}}(Q^2,Q^2)
=\frac{\sqrt2 f_\pi}{3}
\Biggl\{1-\frac{\alpha_s}{\pi}
-\left(\frac{\alpha_s}{\pi}\right)^2
\\
&\times \left[\frac{9}{4}\ln\frac{\mu^2}{Q^2}+\frac{43}{12}\right]
+\mathcal O(\alpha_s^3)\Biggr\}.
\end{aligned}
\label{eq:pheno-symmetric}
\end{equation}
This simplicity arises because $T_H^{(k)}$ is $x$-independent, so that all $a_n$ with $n>0$ vanish~\cite{Diehl:2001xe}. 
The symmetric-point pion TFF is intimately connected to the Bjorken sum rule in polarized deeply 
inelastic scattering~\cite{Bjorken:1966jh}: both rely on the light-cone OPE of two electromagnetic currents 
and involve only the nonsinglet axial-current sector~\cite{Melic:2002ij}, with Wilson coefficients independent of 
the external hadronic states. We explicitly verify that the constant and logarithmic terms in Eq.~\eqref{eq:pheno-symmetric} 
reproduce the two-loop Bjorken-sum-rule coefficient~\cite{Larin:1991tj}.

\begin{table}[htbp]
\caption{Lattice QCD determinations of the Gegenbauer moments
of the leading-twist pion DA in the $\overline{\mathrm{MS}}$ scheme at the initial scale
$\mu_0=2$~GeV.}
\label{tab:pheno-da-inputs}
\centering
\setlength{\tabcolsep}{6pt}
\begin{tabular}{@{}lcccc@{}}
\hline\hline
 & $a_0(\mu_0)$ & $a_2(\mu_0)$ & $a_4(\mu_0)$ & $a_6(\mu_0)$\\
\hline
{\tt RQCD}~\cite{Bali:2019RQCD}
& 1 & $0.116^{+0.019}_{-0.020}$ & -- & --\\
{\tt LPC}~\cite{LPC:ToAppear}
& 1 & $0.178^{+0.048}_{-0.048}$
& $0.073^{+0.026}_{-0.026}$
& $0.045^{+0.027}_{-0.027}$\\
\hline\hline
\end{tabular}
\end{table}

\prlheading{\color{blue} Phenomenological Exploration}
In the numerical analysis, we parameterize the pion DA using Gegenbauer moments 
from {\tt RQCD}~\cite{Bali:2019RQCD} and the latest {\tt LPC} work~\cite{LPC:ToAppear} 
at $\mu_0=2$\,GeV (see Table~\ref{tab:pheno-da-inputs}). 
Moments are evolved via the three-loop flavor-nonsinglet ERBL kernel~\cite{Braun:2017cih}, 
and $\alpha_s(\mu)$ is evaluated at three loops using \texttt{FAPT}~\cite{Bakulev:2012sm}. 
We use the pion decay constant $f_\pi=130.56\,\mathrm{MeV}$~\cite{PDG2024}.
Central predictions use $\mu^2=\mu_R^2=\mu_F^2=2\overline{Q}^2$, 
with uncertainties estimated by varying $\mu^2\in[\overline{Q}^2,4\overline{Q}^2]$ 
and propagating the input-moment errors from Table~\ref{tab:pheno-da-inputs}.

\begin{figure}[!tbp]
\centering
\begin{tabular}{@{}c@{\hspace{0.04\linewidth}}c@{}}
\includegraphics[width=0.48\linewidth]{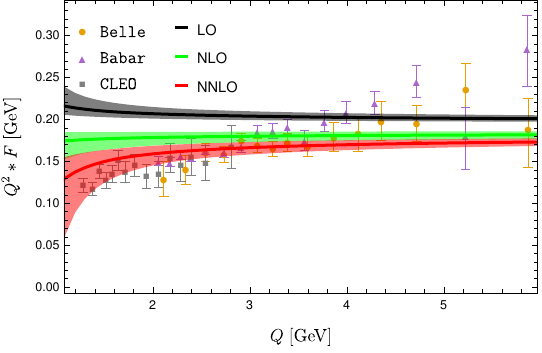} &
\includegraphics[width=0.48\linewidth]{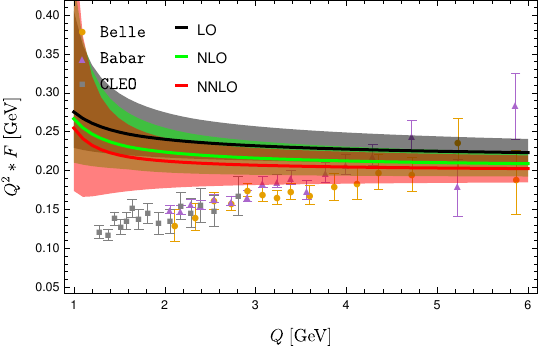} \\[2pt]
{\footnotesize (a) {\tt RQCD}} &
{\footnotesize (b) {\tt LPC}}
\end{tabular}
\caption{Singly virtual TFF $Q^2F(Q^2,0)$ versus $Q$ at LO, NLO, and NNLO accuracy, 
compared with {\tt CLEO}~\cite{CLEO:1998TFF}, {\tt BaBar}~\cite{BaBar:2009mc} and {\tt Belle}~\cite{Belle:2012wwz}
data. Panels (a) and (b) use {\tt RQCD} and {\tt LPC} pion DAs, 
respectively; black, green, and red curves denote LO, NLO, and NNLO predictions.}
\label{fig:tff-single-virtual}
\end{figure}

\begin{figure}[!tbp]
\centering
\begin{tabular}{@{}c@{\hspace{0.04\linewidth}}c@{}}
\includegraphics[width=0.48\linewidth]{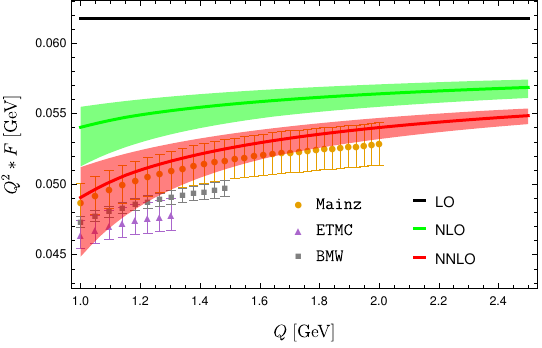} &
\includegraphics[width=0.48\linewidth]{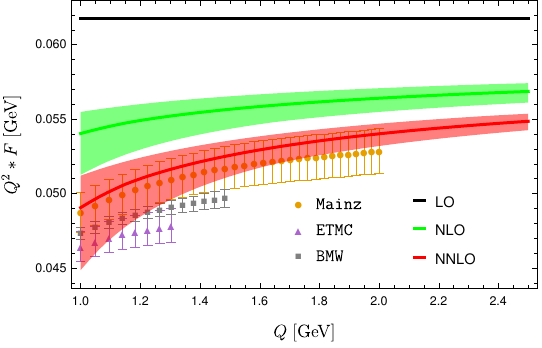} \\[2pt]
{\footnotesize (a) {\tt RQCD}} &
{\footnotesize (b) {\tt LPC}}
\end{tabular}
\caption{pQCD predictions for $Q^2F(Q^2,Q^2)$ at the symmetric point ($\omega=0$) versus $Q$, compared with {\tt Mainz}~\cite{Gerardin:2019vio}, {\tt ETMC}~\cite{Alexandrou:2023PionTFF}, and {\tt BMW}~\cite{Gerardin:2025PseudoscalarTFF} lattice results. Curve styles follow Fig.~\ref{fig:tff-single-virtual}; panels (a) and (b) use {\tt RQCD} and {\tt LPC} pion DAs, respectively.}
\label{fig:tff-symmetric}
\end{figure}

\begin{figure}[!t]
\centering
\begin{tabular}{@{}c@{\hspace{0.04\linewidth}}c@{}}
\includegraphics[width=0.48\linewidth]{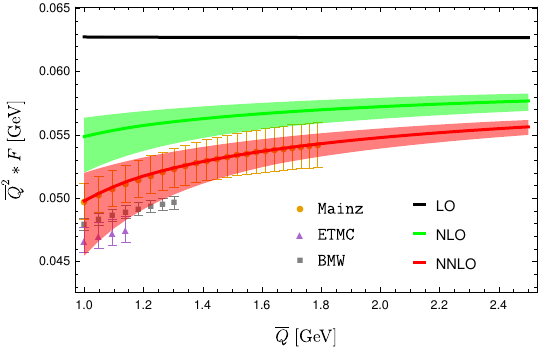} &
\includegraphics[width=0.48\linewidth]{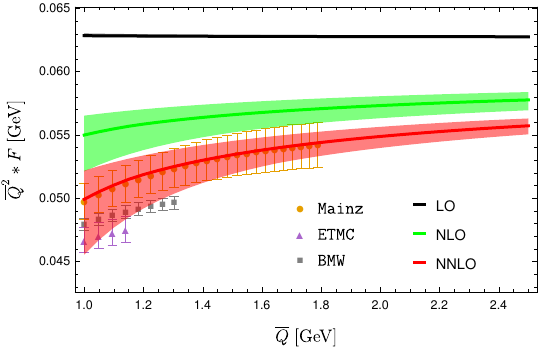} \\[2pt]
{\footnotesize (a) {\tt RQCD}, $\omega=0.25$} &
{\footnotesize (b) {\tt LPC}, $\omega=0.25$} \\[8pt]
\includegraphics[width=0.48\linewidth]{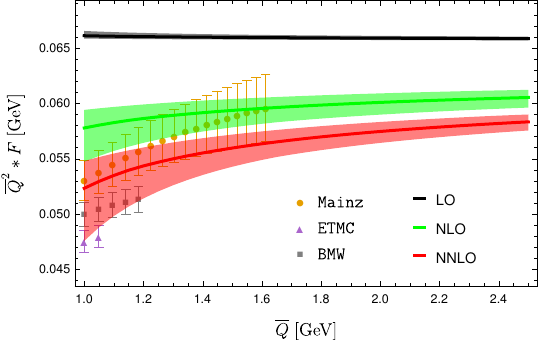} &
\includegraphics[width=0.48\linewidth]{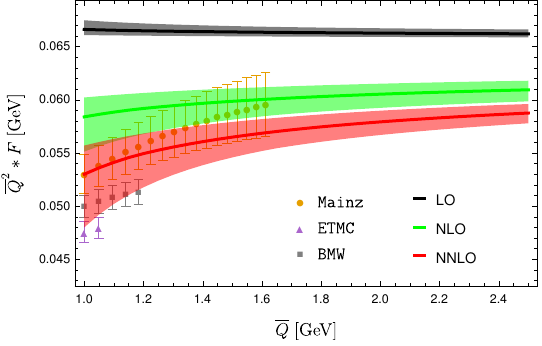} \\[2pt]
{\footnotesize (c) {\tt RQCD}, $\omega=0.5$} &
{\footnotesize (d) {\tt LPC}, $\omega=0.5$} \\[8pt]
\includegraphics[width=0.48\linewidth]{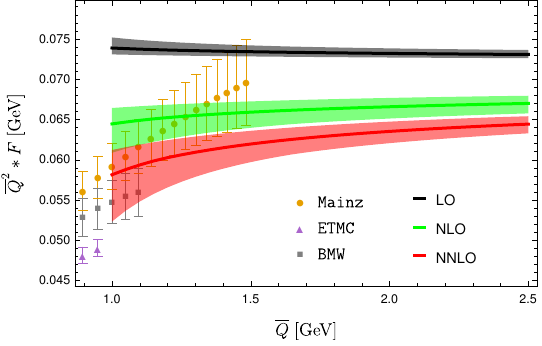} &
\includegraphics[width=0.48\linewidth]{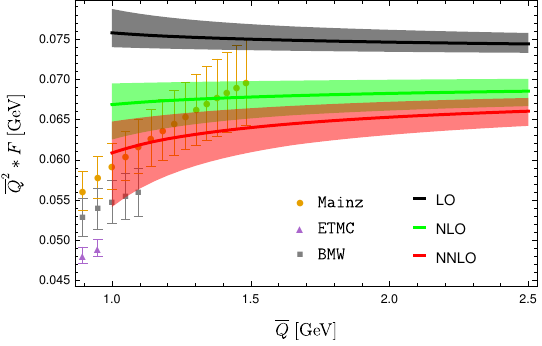} \\[2pt]
{\footnotesize (e) {\tt RQCD}, $\omega=0.75$} &
{\footnotesize (f) {\tt LPC}, $\omega=0.75$}
\end{tabular}
\caption{Doubly virtual TFF $\overline{Q}^2F(Q_1^2,Q_2^2)$ versus $\overline{Q}$ for (a,b) $\omega=0.25$, (c,d) $\omega=0.5$, and (e,f) $\omega=0.75$. Lattice sources and pQCD curve styles follow Fig.~\ref{fig:tff-symmetric}; 
left and right columns use {\tt RQCD} and {\tt LPC} pion DAs, respectively.}
\label{fig:tff-asymmetric}
\end{figure}

Figure~\ref{fig:tff-single-virtual} compares the singly virtual TFF at LO, NLO, and NNLO with {\tt CLEO}~\cite{CLEO:1998TFF}, {\tt BaBar}~\cite{BaBar:2009mc}, and {\tt Belle}~\cite{Belle:2012wwz} 
data over a wide $Q^2$ range. Both NLO and NNLO corrections 
progressively lower the prediction, with the NNLO shift diminishing at higher virtualities. 
The overall agreement between the NNLO prediction and the data appears satisfactory.

In the absence of experimental data for the doubly virtual TFF, we compare our $\gamma^*\gamma^*\to \pi^0$ predictions with recent lattice determinations at moderately large $Q_i^2$. The symmetric configuration ($\omega=0$) is shown in Fig.~\ref{fig:tff-symmetric}, while the asymmetric cases ($\omega=0.25$, $0.5$, $0.75$) are displayed in Fig.~\ref{fig:tff-asymmetric}. We confront our pQCD predictions with results from the {\tt Mainz}~\cite{Gerardin:2019vio}, {\tt ETMC}~\cite{Alexandrou:2023PionTFF}, and {\tt BMW}~\cite{Gerardin:2025PseudoscalarTFF} collaborations, imposing $\overline{Q}\geq 1\,\mathrm{GeV}$ to ensure the applicability of perturbative QCD. The NNLO correction is negative and becomes more pronounced as $\overline{Q}$ decreases. Our NNLO predictions, based on both {\tt RQCD} and {\tt LPC} inputs, agree reasonably well with the lattice results over the displayed range.
\begin{figure}[!t]
\centering
\begin{tabular}{@{}c@{\hspace{0.04\linewidth}}c@{}}
\includegraphics[width=0.48\linewidth]{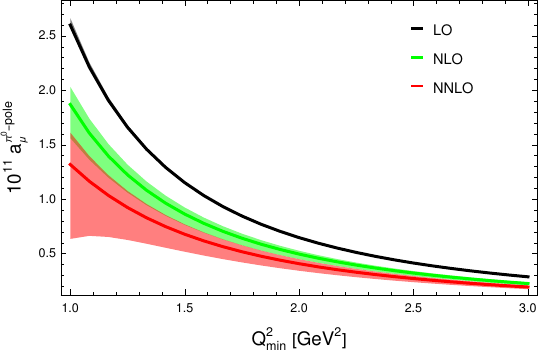} &
\includegraphics[width=0.48\linewidth]{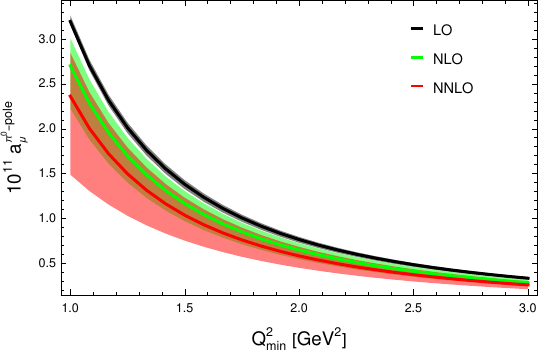} \\[2pt]
{\footnotesize (a) {\tt RQCD}} &
{\footnotesize (b) {\tt LPC}}
\end{tabular}
\caption{pQCD contribution to $a_\mu^{\pi^0\text{-pole}}$ versus $Q_{\min}^2$. Black, green, 
and red curves denote cumulative LO, NLO, and NNLO results 
for {\tt RQCD} (a) and {\tt LPC} (b) pion DAs, respectively.}
\label{fig:hlbl-pion-pole}
\end{figure}

The $\gamma^{(*)}\gamma^*\to\pi^0$ TFFs play a pivotal role in determining the pion-pole HLbL 
contribution 
to the muon anomalous magnetic moment, $a_\mu^{\pi^0\text{-pole}}$, which admits the dispersive representation~\cite{Jegerlehner:2009ry, Aoyama:2020ynm}:
\begin{align}
a_\mu^{\pi^0\text{-pole}}
&=\left(\frac{\alpha}{\pi}\right)^3
\int_0^\infty\dd Q_1\int_0^\infty\dd Q_2
\int_{-1}^{1}\dd\cos\theta
\nonumber\\
&\times\Big[
w_1(Q_1,Q_2,\cos\theta)F(Q_1^2,Q_3^2)F(Q_2^2,0)
\nonumber\\
&+
w_2(Q_1,Q_2,\cos\theta)F(Q_1^2,Q_2^2)F(Q_3^2,0)
\Big],
\label{eq:pion-pole-amu}
\end{align}
where $Q_3^2=Q_1^2+Q_2^2+2Q_1Q_2\cos\theta$. The weight functions $w_{1,2}$ incorporate 
the integration measure and pion propagators~\cite{Aoyama:2020ynm}.

We now isolate the pQCD contribution to Eq.~\eqref{eq:pion-pole-amu}. Assuming $Q_{\min}\gg \Lambda_{\rm QCD}$ to ensure the validity of collinear factorization, we restrict the integration domain to $Q_2^2>Q_{\min}^2$ and $\max(Q_1^2,Q_3^2)>Q_{\min}^2$ for the first term in Eq.~\eqref{eq:pion-pole-amu}, 
and to $Q_3^2>Q_{\min}^2$ and $\max(Q_1^2,Q_2^2)>Q_{\min}^2$ for the second.

Figure~\ref{fig:hlbl-pion-pole} shows the dependence of the pQCD contribution to $a_\mu^{\pi^0\text{-pole}}$ on the lower Euclidean momentum cutoff $Q_{\min}$, using {\tt RQCD} and {\tt LPC} pion DAs. At $Q_{\min}=1\,\mathrm{GeV}$, the NNLO central values are $1.32\times10^{-11}$ ({\tt RQCD}) and $2.36\times10^{-11}$ ({\tt LPC}). The pQCD contribution decreases monotonically with increasing $Q_{\min}$, and QCD radiative corrections systematically lower the predictions. For comparison, lattice determinations of the full pion-pole contribution range from $56.7(3.2)\times10^{-11}$~\cite{Alexandrou:2023PionTFF} to $61.2(1.7)\times10^{-11}$~\cite{Lin:2025PionPole,Gerardin:2019vio,Gerardin:2025PseudoscalarTFF}. 
Our NNLO predictions thus account for about 2.2\text{--}4.2\% of the full pion-pole contribution.

The {\tt BMW} analysis~\cite{Gerardin:2025PseudoscalarTFF} indicates that configurations with all three Euclidean momenta below $1\,\mathrm{GeV}$ account for approximately 84\% of the pion-pole contribution. Our calculation encompasses configurations with at least two large Euclidean momenta but excludes the region characterized by two low and one high momentum, which constitutes the remaining 16\%. Consequently, our predictions lie significantly below this remainder, consistent with the dominance of low-virtuality configurations observed in lattice studies.

\par \prlheading{\color{blue} Summary}
In this work, we present the first complete NNLO calculation in $\alpha_s$ of the $\gamma^*\gamma^{*}\to \pi^0$ TFF 
for general doubly virtual kinematics. The calculation is performed in the KM prescription and converted to the 
$\overline{\mathrm{MS}}$ scheme. Our result reproduces the known singly virtual limit, 
and the symmetric limit agrees with the polarized Bjorken sum rule.

Employing the pion DAs from the {\tt RQCD} and {\tt LPC} collaborations, we benchmark our NNLO predictions against available experimental and lattice data. We observe that the NNLO corrections are consistently negative. In the singly virtual regime, the {\tt RQCD}-based prediction provides a superior description of the {\tt BaBar} and {\tt Belle} $\gamma\gamma^*\to \pi^0$ data compared to the {\tt LPC} input. Furthermore, in the doubly virtual case, these NNLO corrections become increasingly pronounced as the average photon virtuality $\overline{Q}^2$ decreases. Notably, our NNLO predictions achieve good agreement with various lattice determinations for generic $\omega$.

We also estimate the pQCD contribution to the pion-pole term in the muon $g-2$ hadronic light-by-light scattering. 
We find that the pQCD contribution amounts to approximately 2.2\text{-}4.2\% of the full pion-pole contribution.

A natural extension of this work is to analytically continue the doubly virtual pion TFF from the spacelike to the timelike domain. This would enable the exploration of NNLO QCD corrections to $e^+e^-\to \gamma^* \to \pi^0 + (\gamma^*\to) l^+ l^-$, as well as to doubly deeply virtual Compton scattering in the axial-vector channel.

\prlheading{\color{blue} Note added} 
While this manuscript was being finalized, a related work on the NNLO QCD corrections to 
the $\gamma^*\gamma^*\to \pi^0$ TFF appeared on arXiv~\cite{Shi:2026DoubleVirtual}, where the 
NDR and Larin schemes were employed.

\begin{acknowledgments}
We are grateful to Siwei Hu, Zelong Liu, and Tongzhi Yang for valuable discussions concerning the 
perturbative calculation of the pion DA.
We also thank Jun Hua for kindly providing the latest {\tt LPC} Collaboration results for the 
Gegenbauer moments of the pion DA prior to their public arXiv release.
The work of W.~C. is supported in part by the NNSFC under Grant No.~11975200.
The work of F.~F. is supported in part by the NNSFC under Grant No.~12275353.
The work of Y.~J. and G.~T. is supported in part by the NNSFC under Grant No.~12475090.

During the preparation of this manuscript, the authors employed the large language 
model {\tt Qwen4-Max} to refine the English presentation, and utilized {\tt GPT-5.6} 
to streamline and condense the analytical expressions in Eqs.~(A16), (B10), (B11), (B12), (C15), and (D3). 
All content generated or modified by these tools has been carefully reviewed and verified for physical and mathematical accuracy by the authors, who take full responsibility for the final version of the manuscript.
\end{acknowledgments}


\clearpage
\onecolumngrid
\appendix
\allowdisplaybreaks[1]
\setcounter{secnumdepth}{2}

\section{Perturbative matching of $\gamma^*\gamma^*\to\pi^0$ 
transition form factor in the KM scheme}
\label{app:km-matching}
\label{app:km-partonic-matching}

We consider the process $\gamma^*(q_1)\gamma^*(q_2)\to\pi^0(p)$ with $p=q_1+q_2$, where $q_i^2=-Q_i^2<0$ ($i=1,2$) denote the spacelike virtualities of the two off-shell photons. The $\gamma^*\gamma^*\to\pi^0$ transition form factor (TFF), $F(Q_1^2,Q_2^2)$, is defined through the 
following correlation function
\begin{align}
 \mathcal T^{\mu\nu}(q_1,p)
 &\equiv \int\!\dd^4y\,e^{-iq_1\cdot y}
 \langle\pi^0(p)|T\{j_{\rm em}^\mu(y)j_{\rm em}^\nu(0)\}|0\rangle
=i\epsilon^{\mu\nu\xi\eta}q_{1\xi}p_{\eta}
 F(Q_1^2,Q_2^2).
\label{app:A:eq:tff-definition}
\end{align}
The pion TFF satisfies the Bose symmetry, $F(Q_1^2,Q_2^2)=F(Q_2^2,Q_1^2)$.
 
When at least one photon is highly virtual, 
i.e., $Q_{1,2}^2\gg \Lambda_{\rm QCD}^2$, 
the doubly virtual pion TFF admits a leading-twist collinear factorization in perturbative QCD:
\begin{equation}
    F(Q_1^2,Q_2^2) =\frac{f_\pi}{\sqrt{2}}(e_u^2-e_d^2)
    \int_0^1\!\dd x\,
    {\mathcal T_H}(x,Q_1^2,Q_2^2;\mu_R,\mu_F)\,\phi_\pi(x,\mu_F),
\label{app:A:eq:factorization}
\end{equation}
where $e_u=2/3$ and $e_d=-1/3$ are the up- and down-quark electric charges. Here, $\mathcal T_H$ denotes the perturbatively calculable hard-scattering kernel, $\phi_\pi$ the leading-twist pion distribution amplitude, and $\mu_R$ and $\mu_F$ the renormalization and factorization scales, respectively.

Since the hard-scattering kernel (coefficient function) $\mathcal T_H$ is insensitive to long-distance dynamics, it is legitimate to replace the physical pion in the perturbative matching by a fictitious state---a free, massless, collinear, color-singlet, isotriplet $q\bar{q}$ pair, or concretely, ${1\over\sqrt{2}}(u\bar{u}-d\bar{d})$. The light-cone operator product expansion (OPE) then implies that the correlation function in Eq.~\eqref{app:A:eq:tff-definition}, corresponding to the partonic process $\gamma^*(q_1)\gamma^*(q_2)\to q(x p)\bar{q}(\bar x p)$ with all external Dirac spinors stripped off, obeys the factorization formula:
\begin{equation}
    \bigl[\mathcal{T}^{\mu\nu}\bigr]^{\alpha}{}_{\beta}(x)
    =\int_0^1\!\dd u\,\bigl[(\mathcal T_H)^{\mu\nu}\bigr]^{\rho}{}_{\sigma}(u)\,
    \Phi^{\alpha\sigma}{}_{\rho\beta}(u,x),
\label{app:A:eq:open-index-matching}
\end{equation}
where $\Phi^{\alpha\sigma}{}_{\rho\beta}$ is the renormalized 
DA of the free $q\bar{q}$ pair, defined in Eq.~\eqref{app:eq:km-lcda-definition} of Appendix~\ref{app:km-da-renormalization}; $\alpha,\beta$ are the external spinor indices of the $q\bar{q}$ pair, and $\rho,\sigma$ those of the light-ray operator fields appearing in the DA definition. The hard matrix $\bigl[(\mathcal T_H)^{\mu\nu}\bigr]^\rho{}_{\sigma}$ is then determined order by order in $\alpha_s$ by computing $\bigl[\mathcal T^{\mu\nu}\bigr]^\alpha{}_{\beta}$ and $\Phi^{\alpha\sigma}{}_{\rho\beta}$ simultaneously in perturbation theory.

Starting at one loop, the covariant projector technique---commonly used to project out the correct pion quantum numbers from the QCD amplitude and the DA---becomes problematic for the $\gamma^*\gamma^{(*)}\to\pi^0$ TFF. The reason is that Dirac traces involving a single $\gamma_5$ are inherently ambiguous in dimensional regularization (DR)~\cite{Larin:1993tq}, requiring special care. 
In line with the recent work on NLO QCD corrections to the nucleon Dirac form factor~\cite{chen:2024} we adopt the Kr\"ankl--Manashov (KM) scheme~\cite{KraenklManashov2011}: 
the spinor indices of external quarks and the light-ray operator are kept open throughout the Dirac algebra, operator renormalization, and collinear subtraction in $d=4-2\epsilon$ dimensions. 
The projection onto the fictitious pion state is performed only afterward, 
using four-dimensional Dirac matrices. This procedure avoids the dilemma of defining $\gamma_5$ away from four dimensions and preserves four-dimensional Fierz identities in the final physical projection. An alternative viable treatment was employed by Gao et al.~\cite{Gao:2021iqq} in their two-loop calculation of the singly virtual pion TFF, where an explicit evanescent operator and its mixing into the physical operator enter the collinear subtraction.

As detailed in Appendix~\ref{app:km-da-renormalization}, the renormalized pion DA is related to the bare one via
\begin{equation}
 \Phi^{\alpha\sigma}{}_{\rho\beta}(u,x)
 =(\mathcal Z_{\mathrm{KM}})^{\lambda\sigma}{}_{\rho\eta}(u,y)
  \mathop{\otimes}_{y}
  \Phi_{\rm B}^{\alpha\eta}{}_{\lambda\beta}(y,x),
 \label{App:A:eq:km-da-renormalization}
\end{equation}
where $\mathop{\otimes}_{y}$ denotes the convolution integral over $0\leq y\leq1$, and the renormalization factor $\mathcal{Z}_{\mathrm{KM}}$ admits the perturbative expansion:
\begin{equation}
    \mathcal Z_{\mathrm{KM}}
    =\mathcal Z_{\mathrm{KM}}^{(0)}
    +\frac{\alpha_s}{\pi}\,\mathcal Z_{\mathrm{KM}}^{(1)}
    +\Bigl(\frac{\alpha_s}{\pi}\Bigr)^{\!2}\mathcal Z_{\mathrm{KM}}^{(2)}+\mathcal O(\alpha_s^3).
\end{equation}
 
For massless, collinear, on-shell external quarks, the bare DA loop integrals are scaleless and vanish in dimensional regularization, yielding
$\Phi_{\rm B}^{\alpha\sigma}{}_{\rho\beta}(u,x)
=\delta(u-x)\delta^\alpha{}_{\rho}\delta^\sigma{}_{\beta}$.
According to Eq.~\eqref{App:A:eq:km-da-renormalization}, the renormalized DA of the $q\bar{q}$ pair
is then directly identified with the renormalization factor in the KM scheme, i.e.,
$\Phi^{\alpha\sigma}{}_{\rho\beta}(u,x)
=(\mathcal Z_{\rm KM})^{\alpha\sigma}{}_{\rho\beta}(u,x)$.

The hard function in Eq.~(\ref{app:A:eq:open-index-matching}) admits the perturbative expansion,
\begin{equation}
 {\mathcal T_H}^{\mu\nu}
 = (T_H^{(0)})^{\mu\nu}
  +\frac{\alpha_s}{\pi}\, (T_H^{(1)})^{\mu\nu}
  +\Bigl(\frac{\alpha_s}{\pi}\Bigr)^{\!2} (T_H^{(2)})^{\mu\nu}
  +\mathcal O(\alpha_s^3),
\label{Hard:function:perturbative:expansion}
\end{equation}
where the spinor indices of $\mathcal T_H$ are suppressed for brevity.

By evaluating both sides of Eq.~(\ref{app:A:eq:open-index-matching}) perturbatively, 
we determine the hard function order by order in strong coupling through the matching relations below:
\begin{subequations}
\begin{align}
 \bigl[(T_H^{(0)})^{\mu\nu}\bigr]^{\alpha}{}_{\beta}(x)
 &=\bigl[(\mathcal{T}^{(0)})^{\mu\nu}\bigr]^{\alpha}{}_{\beta}(x),
 \\
 \bigl[(T_H^{(1)})^{\mu\nu}\bigr]^{\alpha}{}_{\beta}(x)
 &=\bigl[(\mathcal{T}^{(1)})^{\mu\nu}\bigr]^{\alpha}{}_{\beta}(x)
 -\bigl[(T_H^{(0)})^{\mu\nu}\bigr]^{\rho}{}_{\sigma}(u)
 \mathop{\otimes}_{u}
 (\mathcal Z_{\rm KM}^{(1)})^{\alpha\sigma}{}_{\rho\beta}(u,x),
\label{app:eq:matching-one:loop:order}
 \\
 \bigl[(T_H^{(2)})^{\mu\nu}\bigr]^{\alpha}{}_{\beta}(x)
 &=\bigl[(\mathcal{T}^{(2)})^{\mu\nu}\bigr]^{\alpha}{}_{\beta}(x)
 -\bigl[(T_H^{(1)})^{\mu\nu}\bigr]^{\rho}{}_{\sigma}(u)
 \mathop{\otimes}_{u}
 (\mathcal Z_{\rm KM}^{(1)})^{\alpha\sigma}{}_{\rho\beta}(u,x)
 -\bigl[(T_H^{(0)})^{\mu\nu}\bigr]^{\rho}{}_{\sigma}(u)
 \mathop{\otimes}_{u}
 (\mathcal Z_{\rm KM}^{(2)})^{\alpha\sigma}{}_{\rho\beta}(u,x).
\end{align}
 \label{app:eq:matching-orders}
\end{subequations}

The renormalization factor $\mathcal Z_{\rm KM}$ entering Eq.~(\ref{App:A:eq:km-da-renormalization})
admits an expansion in a complete basis of Dirac tensors:
\begin{equation}
 (\mathcal Z_{\rm KM})^{\alpha\sigma}{}_{\rho\beta}(u,x)
 =\sum_{j=0,2,\ldots}\mathcal Z_{j}(u,x)\,
 (W_j)^{\alpha\sigma}{}_{\rho\beta},
\label{app:eq:km-tensors}
\end{equation}
where the basis tensors $(W_j)^{\alpha\sigma}{}_{\rho\beta}$ are built from totally antisymmetrized products
of $j$ Dirac $\gamma$ matrices in $d$ spacetime dimensions:
\begin{equation}
 (W_0)^{\alpha\sigma}{}_{\rho\beta}
 =\delta^{\alpha}_{\rho}\delta^{\sigma}_{\beta},
 \qquad
 (W_j)^{\alpha\sigma}{}_{\rho\beta}
 =(\gamma^{[\mu_1\ldots\mu_j]})^{\alpha}{}_{\rho}
  (\gamma_{[\mu_1\ldots\mu_j]})^{\sigma}{}_{\beta},
\end{equation}
with the antisymmetrized product defined by
\begin{equation}
 \gamma^{[\mu_1\ldots\mu_j]}
 \equiv \frac{1}{j!}\sum_{\sigma\in S_j}\operatorname{sgn}(\sigma)\,
 \gamma^{\mu_{\sigma(1)}}\cdots\gamma^{\mu_{\sigma(j)}}.
\end{equation}

The QCD amplitude $\mathcal{T}^{\mu\nu}$ in Eq.~(\ref{app:A:eq:open-index-matching})
admits an analogous expansion in a Dirac basis spanned by
$\widetilde{\gamma}^{[\lambda]}$ and $\widetilde{\gamma}^{[\lambda\mu\nu]}$.
We emphasize that the tilded $\gamma$ matrices are identical to those appearing in $W_j$;
the tilde serves solely to distinguish their occurrence in the QCD amplitude from that
in the DA renormalization factor.
We use the abbreviations $\widetilde{\gamma}^{[q_1]}=q_{1\lambda}\widetilde{\gamma}^{\lambda}$
and $\widetilde{\gamma}^{[q_1\mu\nu]}=q_{1\lambda}\widetilde{\gamma}^{[\lambda\mu\nu]}$.

We now present the explicit one-loop matching procedure.
As detailed in Appendix~\ref{app:km-da-renormalization},
with $\bar x=1-x$ and $\bar u=1-u$, the tree-level and one-loop
renormalization factors read
\begin{subequations}
\begin{align}
 (\mathcal Z_{\rm KM}^{(0)})^{\alpha\sigma}{}_{\rho\beta}(u,x)={}&
 \delta(u-x)\,\delta^{\alpha}_{\rho}\delta^{\sigma}_{\beta},
\\
 (\mathcal Z_{\rm KM}^{(1)})^{\alpha\sigma}{}_{\rho\beta}(u,x)
 ={}&-\frac{C_F}{2\epsilon}
 \bigl[\theta(x-u)\,f(u,x)+(u\to\bar u,x\to\bar x)\bigr]_+
 (W_0)^{\alpha\sigma}{}_{\rho\beta}
\nonumber \\
 &+\frac{C_F}{8\epsilon}
 \left[\theta(x-u)\,\frac{u}{x}+(u\to\bar u,x\to\bar x)\right]
 (W_2)^{\alpha\sigma}{}_{\rho\beta},
\label{app:A:ZKM:one-loop:order}
\end{align}
\label{app:A:eq:partonic-da-low-orders}
\end{subequations}
where 
\begin{equation}
  f(u,x)=\frac{u}{x}\bigl[1+(x-u)^{-1}\bigr],
\label{def:f:function}
\end{equation}
and the ``$+$'' prescription acts on the first argument and is defined by
\begin{equation}
    \int_0^1\!du\,[F(u,x)]_+\,g(u)
    =\int_0^1\!du\,F(u,x)\,\bigl[g(u)-g(x)\bigr].
\end{equation}
We note that the residue of the $W_0$-related pole in Eq.~\eqref{app:A:ZKM:one-loop:order} coincides with the standard leading-order ERBL evolution kernel~\cite{EfremovRadyushkin1980,Lepage:1979zb}.

On the QCD side, the tree-level amplitude reads
\begin{equation}
\begin{aligned}
 \bigl[(T_H^{(0)})^{\mu\nu}\bigr]^\alpha{}_\beta(x)={}&
 \bigl[(\mathcal{T}^{(0)})^{\mu\nu}\bigr]^\alpha{}_\beta(x)
 =\frac{\overline{Q}^{\,2}}
 {(\bar x\,Q_1^2+x\,Q_2^2)\,(x\,Q_1^2+\bar x\,Q_2^2)}
\\
  &\times\Bigl\{-2\,\overline{Q}^{\,2}\,\widetilde{\gamma}^{[q_1\mu\nu]}
   +(2x-1)\bigl[(Q_1^2-Q_2^2)
  (q_1^\mu\,\widetilde{\gamma}^{[\nu]}+q_1^\nu\,\widetilde{\gamma}^{[\mu]}-g^{\mu\nu}\,\widetilde{\gamma}^{[q_1]})
  -2\,Q_1^2\,p^\nu\,\widetilde{\gamma}^{[\mu]}\bigr]\Bigr\}^\alpha{}_\beta,
\end{aligned}
 \label{app:A:eq:tree-amplitude}
\end{equation}
where $\overline{Q}^2\equiv(Q_1^2+Q_2^2)/2$, and the Dirac equation for massless on-shell 
external states has been employed to simplify the spinor structure.

The one-loop renormalized QCD amplitude can be written as
\begin{equation}
\begin{aligned}
 \bigl[(\mathcal{T}^{(1)})^{\mu\nu}\bigr]^\alpha{}_\beta(x)={}&
 \Bigl\{-\widetilde{\gamma}^{[q_1\mu\nu]}\,A_1
 +q_1^\mu\,\widetilde{\gamma}^{[\nu]}\,A_2
 +q_1^\nu\,\widetilde{\gamma}^{[\mu]}\,(A_2+\omega A_3)
 \\
 &-\frac{1+\omega}{\omega}\,p^\nu\,\widetilde{\gamma}^{[\mu]}\,A_2
 +g^{\mu\nu}\,\widetilde{\gamma}^{[q_1]}\,(-A_2+A_3)
 +\frac{q_1^\mu q_1^\nu}{\overline{Q}^{\,2}}\,\widetilde{\gamma}^{[q_1]}\,A_3
 \Bigr\}^\alpha{}_\beta+O(\epsilon),
\end{aligned}
 \label{app:eq:one-loop-amplitude}
\end{equation}
where $\omega=(Q_1^2-Q_2^2)/(Q_1^2+Q_2^2)$ quantifies the asymmetry of the photon virtualities.
The scalar coefficient functions are given by
\begin{subequations}
\begin{align}
 A_1={}&
 C_F\Biggl\{\left(\frac{1}{\epsilon}+L_{\overline{Q}}\right)\Biggl[
 \frac{1}{4(1-z)}\left(
 -\frac32-\frac{(1-\omega)(z-1-2\omega)}{\omega(\omega-z)}
 \ln\frac{1-z}{1-\omega}\right)\Biggr]
 \nonumber\\
 &+\frac{1}{4(1-z)}\Biggl[
 -\frac92+\frac32\ln(1-z)
 +\frac{1-\omega}{2\omega(\omega-z)}
 \ln\frac{1-z}{1-\omega}
 \Biggl[(z-1-2\omega)\ln\bigl[(1-z)(1-\omega)\bigr]
 +10+6\omega-10z\Biggr]\Biggr]\Biggr\}\nonumber\\
 &+(z\to-z,\omega\to\omega)+(z\to z,\omega\to-\omega)
 +(z\to-z,\omega\to-\omega)\\
 A_2={}&
 C_F\Biggl\{\left(\frac{1}{\epsilon}+L_{\overline{Q}}\right)\Biggl[
 -\frac{3 z}{8(1-z^2)}
 -\frac{z(1+\omega)(-2\omega^2+2\omega+z^2-1)\ln(1+\omega)}
 {4\omega(\omega^2-z^2)(1-z^2)}
 +\frac{(1+z^2-2\omega^2)\ln(1-z)}
 {4(\omega^2-z^2)(1-z)}\Biggr]
 \nonumber\\
 &+\Biggl[-\frac{9 z}{8(1-z^2)}
 +\frac{z\ln(1+\omega)}{8\omega(\omega^2-z^2)(1-z^2)}
 \Biggl[(1+\omega)(-2\omega^2+2\omega+z^2-1)\ln(1+\omega)\nonumber\\
 &\qquad-2(-3\omega^3+3\omega+2z^2-2)\Biggr]
 -\frac{\ln(1-z)}{8(\omega^2-z^2)(1-z)}
 \Biggl[(1+z^2-2\omega^2)\ln(1-z)
 +3\omega^2+3z^2-2z-4\Biggr]\Biggr]\Biggr\}\nonumber\\
 &-(z\to-z,\omega\to\omega)+(z\to z,\omega\to-\omega)
 -(z\to-z,\omega\to-\omega),\\
 A_3={}&
 \frac{C_F}{\omega(\omega^2-z^2)}
 \left[z\ln\frac{1+\omega}{1-\omega}
 -\omega\ln\frac{1+z}{1-z}\right],
\end{align}
\end{subequations}
where $z=(2x-1)\omega$ and $L_{\overline{Q}}=\ln(\mu^2/\overline{Q}^2)$.
For simplicity, we have adopted a common renormalization and factorization scale, $\mu_R=\mu_F=\mu$.
Higher-order terms in $\epsilon$, suppressed here, are retained when these expressions enter the two-loop matching.

Substituting Eqs.~(\ref{app:A:ZKM:one-loop:order}) and
(\ref{app:eq:one-loop-amplitude}) into the one-loop matching relation
Eq.~(\ref{app:eq:matching-one:loop:order}) and contracting the spinor
structures in $d=4-2\epsilon$ dimensions, we make use of the following
identities:
\begin{subequations}
\label{app:eq:dirac-contractions}
\begin{align}
 (\gamma^{[\mu_1\mu_2]})^\alpha{}_\rho
  (\widetilde{\gamma}^{\kappa})^\rho{}_\sigma
  (\gamma_{[\mu_1\mu_2]})^\sigma{}_\beta
 &=-(d-1)(d-4)
  (\widetilde{\gamma}^{\kappa})^\alpha{}_\beta,
 \\
 (\gamma^{[\mu_1\mu_2]})^\alpha{}_\rho
  (\widetilde{\gamma}^{[q_1\mu\nu]})^\rho{}_\sigma
  (\gamma_{[\mu_1\mu_2]})^\sigma{}_\beta
 &=-(d-4)(d-9)
  (\widetilde{\gamma}^{[q_1\mu\nu]})^\alpha{}_\beta,
 \\
 (\gamma^{[\mu_1\mu_2\mu_3\mu_4]})^\alpha{}_\rho
  (\widetilde{\gamma}^{\kappa})^\rho{}_\sigma
  (\gamma_{[\mu_1\mu_2\mu_3\mu_4]})^\sigma{}_\beta
 &=(d-1)(d-2)(d-3)(d-8)
  (\widetilde{\gamma}^{\kappa})^\alpha{}_\beta,
 \\
 (\gamma^{[\mu_1\mu_2\mu_3\mu_4]})^\alpha{}_\rho
  (\widetilde{\gamma}^{[q_1\mu\nu]})^\rho{}_\sigma
  (\gamma_{[\mu_1\mu_2\mu_3\mu_4]})^\sigma{}_\beta
 &=(d-3)(d-8)(d^2-19d+66)
  (\widetilde{\gamma}^{[q_1\mu\nu]})^\alpha{}_\beta.
\end{align}
\end{subequations}
This underscores an essential feature of the KM prescription: the required higher-order terms in $\epsilon$ must be retained consistently, ensuring not only the cancellation of one-loop collinear poles but also a consistent determination of the finite part.

After collinear subtraction, we contract the IR-finite hard function with the following four-dimensional covariant projector:
\begin{equation}
\frac{1}{4}
 \bigl[(\mathcal T_H)^{\mu\nu}(x)\bigr]^\rho{}_{\sigma}
 (\!\not\!p\gamma_5)^\sigma{}_{\rho}=i\epsilon^{\mu\nu\eta\lambda}q_{1\eta}p_\lambda
 \,\mathcal T_H(x).
 \label{eq:hard-pion-projection}
\end{equation}
This projection isolates the IR-finite hard coefficient function.
After stripping off the overall factor $(e_u^2-e_d^2)/(\sqrt{2}\,\overline{Q}^{\,2})$, the dimensionless tree-level and one-loop hard-scattering kernels read
\begin{subequations}
\begin{align}
 T_H^{(0)}(x)={}&
 \frac{2}{1-(2x-1)^2\omega^2},
\label{app:eq:km-tree-kernel}
\\
 T_H^{(1)}(x)={}&\frac{C_F}{4(1-z)}\Biggl\{
 -\frac92+\frac32\bigl[\ln(1-z)-L_{\overline{Q}}\bigr]
 \nonumber \\
 &\qquad+\frac{1-\omega}{2\omega(\omega-z)}\ln\frac{1-z}{1-\omega}
 \Biggl[(z-1-2\omega)
 \bigl[\ln\bigl[(1-z)(1-\omega)\bigr]-2L_{\overline{Q}}\bigr]
 +5+6\omega-5z\Biggr]\Biggr\}
\nonumber \\
 &+(z\to-z,\omega\to\omega)+(z\to z,\omega\to-\omega)+
 (z\to-z,\omega\to-\omega).
\label{app:eq:km-one-loop-kernel}
\end{align}
\end{subequations}

The two-loop hard-scattering kernel can be determined by the same procedure; 
however, its full analytic expression is too lengthy to be presented here and is provided in an ancillary file.

\section{Renormalization of the pion DA through two loops in the KM scheme}
\label{app:km-da-renormalization}

\begin{figure}
\centering
\includegraphics[width=0.8\textwidth]{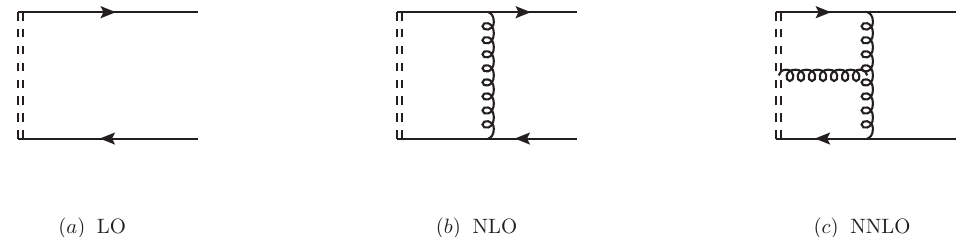}
\caption{Representative Feynman diagrams for the DA of fictitious pion through NNLO. 
The double dashed line denotes the light-like gauge link.}
\label{app:fig:pion-da-feynman-diagrams}
\end{figure}

The leading-twist pion distribution amplitude (DA) is defined as the vacuum-to-pion matrix element 
of a twist-two light-ray operator. Its scale evolution is governed by the Efremov--Radyushkin--Brodsky--Lepage (ERBL) 
equation. 
Since two $\gamma_5$ matrices arise in the calculation of the pion DA, it is customary to adopt the naive dimensional regularization (NDR) prescription, together with the covariant projection method, to facilitate the computation.
The leading order (one-loop) evolution kernel was determined 
in the late 1970s~\cite{EfremovRadyushkin1980,Lepage:1979zb}, 
and the next-to-leading-order (two-loop) kernel was obtained shortly thereafter~\cite{DittesRadyushkin1984,Sarmadi1984,MikhailovRadyushkin1985}. 

To date, a direct brute-force three-loop calculation of pion DA renormalization in momentum space remains absent. Fortunately, by exploiting conformal symmetry at the critical point of QCD in $d=4-2\epsilon$ dimensions, Braun et al.~\cite{Braun:2017cih} reconstructed the three-loop evolution kernel in coordinate space, with a fully analytic representation subsequently provided by Ji et al.~\cite{Ji:2023eni}. 
Very recently, Chen et al.~\cite{Chen:2026ThreeLoopEvolution} derived the complete three-loop ERBL kernel for the flavor-nonsinglet channel in momentum space, leveraging conformal symmetry and Fourier transformations.

In this section we present the computation of the pion DA renormalization in the KM scheme 
through two-loop order. To the best of our knowledge, this constitutes the first complete determination of the pion DA renormalization within the KM scheme.

We define the DA of a free, massless, collinear iso-nonsinglet color-singlet $q\bar{q}$ pair via the following 
matrix element of the light-ray operator:
\begin{equation}
 \langle q^\alpha(xp)\bar q_\beta(\bar x p)|
 [\bar q_\rho(zn)[zn,0]q^\sigma(0)]_{\rm KM}|0\rangle
 =\int_0^1du\,e^{iuzp^+}
 \Phi^{\alpha\sigma}{}_{\rho\beta}(u,x;\mu),
\label{app:eq:km-lcda-definition}
\end{equation}
where $\bar x\equiv 1-x$, $n^\mu$ is a lightlike auxiliary vector, $p^+=n\cdot p$, and $[zn,0]$ denotes the straight Wilson line along the $n$ direction. Color indices are suppressed for brevity.
The subscript ``KM'' indicates that the light-ray operator is renormalized in the KM scheme, and $\Phi^{\alpha\sigma}{}_{\rho\beta}(u,x;\mu)$ denotes the corresponding renormalized distribution amplitude of the free $q\bar{q}$ pair.

The renormalized and bare DAs are related by
\begin{equation}
 \Phi^{\alpha\sigma}{}_{\rho\beta}(u,x)
 =(\mathcal Z_{\mathrm{KM}})^{\lambda\sigma}{}_{\rho\eta}(u,y)
  \mathop{\otimes}_{y}
  \Phi_{\rm B}^{\alpha\eta}{}_{\lambda\beta}(y,x),
\label{app:B:eq:km-da-renormalization}
\end{equation}
where the field and coupling renormalizations have already been incorporated into the bare DA. 
The renormalization factor $\mathcal Z_{\rm KM}(u,x)$ carries the operator's spinor indices and admits the perturbative expansion
\begin{equation}
\mathcal Z_{\mathrm{KM}}(u,x)
 =\mathcal Z_{\rm KM}^{(0)}(u,x)
  +\frac{\alpha_s}{\pi}\,\mathcal Z_{\rm KM}^{(1)}(u,x)
  +\Bigl(\frac{\alpha_s}{\pi}\Bigr)^{\!2}\mathcal Z_{\rm KM}^{(2)}(u,x)
  +\mathcal O(\alpha_s^3).
\label{ZKM:perturbative:expansion}
\end{equation}

To maintain consistency with the kinematic configuration of external quark states in QCD amplitudes, the DA is evaluated with massless, collinear, on-shell quarks. In this setup, all loop integrals contributing to the bare DA are scaleless and hence vanish in dimensional regularization, so that
$\Phi_{\rm B}^{\alpha\sigma}{}_{\rho\beta}(u,x)
=\delta(u-x)\delta^\alpha{}_{\rho}\delta^\sigma{}_{\beta}$.
Substituting this into Eq.~\eqref{app:B:eq:km-da-renormalization}, we obtain
\begin{equation}
 \Phi^{\alpha\sigma}{}_{\rho\beta}(u,x)
 =(\mathcal Z_{\mathrm{KM}})^{\alpha\sigma}{}_{\rho\beta}(u,x).
\label{app:B:eq:km-onshell-da}
\end{equation}
Thus, once $\mathcal{Z}_{\mathrm{KM}}(u,x)$ is determined perturbatively, the KM-renormalized DA follows directly, 
provided that the UV poles are identified with the corresponding IR poles.

To determine $\mathcal Z_{\rm KM}(u,x)$, our primary objective is to isolate the UV poles of the DA of a massless, collinear, iso-nonsinglet $q\bar{q}$ pair through two-loop order.
Rather than adopting Mikhailov and Radyushkin's prescription~\cite{MikhailovRadyushkin1985}, which assigns a common mass to all internal lines (see also the recent determination of the two-loop renormalization of the baryon DA in Ref.~\cite{JiYao:2025}), we regulate the infrared singularities by introducing external off-shellness, while extracting the ultraviolet poles using dimensional regularization.

In general, calculations with off-shell external quarks are gauge dependent and require special care. We therefore work in a general covariant $R_\xi$ gauge to verify that the coefficients of the final UV poles are $\xi$-independent. Reassuringly, after including the renormalization of the gauge parameter, $\xi_{\rm B}=Z_3\xi$ with $A_{\rm B}^{a\mu}=Z_3^{1/2}A^{a\mu}$, together with the renormalization of the gauge field and the QCD coupling~\cite{Blumlein:2021OffshellNS,Gehrmann:2023CovariantOperators}, the extracted operator renormalization kernel is independent of $\xi$, as required by gauge invariance.

To implement the off-shellness regularization, we set $p_1=xp$, $p_2=\bar x p$, 
with $p^2=m^2\neq 0$ and $\not\!p\,u(p_i)=m\,u(p_i)$ for $i=1,2$. Here $m^2$ denotes a small external virtuality 
serving as an infrared regulator, rather than a physical quark mass, 
so that $p_1^2=x^2m^2$ and $p_2^2=\bar x^{\,2}m^2$.

We decompose the DA of the free $q\bar{q}$ pair, as well as the renormalization factor $\mathcal Z_{\rm KM}(u,x)$, 
in the same basis of antisymmetric Dirac tensors $W_j$, as specified in Eq.~(\ref{app:eq:km-tensors}). 
Temporarily suppressing the spinor indices, the tree-level DA reads
\begin{equation}
 \Phi^{(0)}(u,x)=\Phi_{\rm B}^{(0)}(u,x)=\mathcal Z_{\rm KM}^{(0)}(u,x)
 =\delta(u-x)W_0.
\end{equation}

Keeping the spinor indices explicit and using the convolution notation of
Eq.~\eqref{App:A:eq:km-da-renormalization},
we obtain from Eqs.~\eqref{app:B:eq:km-da-renormalization} and \eqref{ZKM:perturbative:expansion} the renormalized DA at one- and two-loop orders:
\begin{subequations}
\begin{align}
 (\Phi^{(1)})^{\alpha\sigma}{}_{\rho\beta}(u,x)
 &=(\Phi_{\rm B}^{(1)})^{\alpha\sigma}{}_{\rho\beta}(u,x)
  +(\mathcal Z_{\rm KM}^{(1)})^{\alpha\sigma}{}_{\rho\beta}(u,x),
  \\
 (\Phi^{(2)})^{\alpha\sigma}{}_{\rho\beta}(u,x)
 &=(\Phi_{\rm B}^{(2)})^{\alpha\sigma}{}_{\rho\beta}(u,x)
  +(\mathcal Z_{\rm KM}^{(2)})^{\alpha\sigma}{}_{\rho\beta}(u,x)
  +(\mathcal Z_{\rm KM}^{(1)})^{\lambda\sigma}{}_{\rho\eta}(u,y)
  \mathop{\otimes}_{y}
  (\Phi_{\rm B}^{(1)})^{\alpha\eta}{}_{\lambda\beta}(y,x).
\end{align}
\end{subequations}
Here both renormalized and bare DAs are expanded as
\begin{equation}
 \Phi(u,x) = \Phi^{(0)}(u,x)+\frac{\alpha_s}{\pi}\,\Phi^{(1)}(u,x)
 +\bigl(\frac{\alpha_s}{\pi}\bigr)^{\!2}\Phi^{(2)}(u,x)+\cdots.
\end{equation}
Note that, owing to the introduction of the off-shellness scale $m^2$, the higher-order corrections to the bare DA no longer vanish. 

Requiring the renormalized DA $\Phi^{(1,2)}(u,x)$ to be free of UV poles for nonzero $m^2$, 
we determine the renormalization factors through ${\cal O}(\alpha_s^2)$ in the $\overline{\rm MS}$ scheme:
\begin{subequations}
\begin{align}
 (\mathcal Z_{\rm KM}^{(1)})^{\alpha\sigma}{}_{\rho\beta}(u,x)
 &=-\bigl[(\Phi_{\rm B}^{(1)})^{\alpha\sigma}{}_{\rho\beta}(u,x)
      \bigr]_{\rm UV},
\\
 (\mathcal Z_{\rm KM}^{(2)})^{\alpha\sigma}{}_{\rho\beta}(u,x)
 &=-\Bigl[(\Phi_{\rm B}^{(2)})^{\alpha\sigma}{}_{\rho\beta}(u,x)
      +(\mathcal Z_{\rm KM}^{(1)})^{\lambda\sigma}{}_{\rho\eta}(u,y)
      \mathop{\otimes}_{y}
      (\Phi_{\rm B}^{(1)})^{\alpha\eta}{}_{\lambda\beta}(y,x)
      \Bigr]_{\rm UV}.
\label{ZKM:two:loop:recursive:determination}
\end{align}
 \label{app:eq:da-uv-recursion}
\end{subequations}
Here $[\ldots]_{\rm UV}$ denotes the extraction of the UV-pole part following 
the projection of the $W_j$ product, as shown in Eq.~\eqref{app:B:eq:W-projection}, onto the $d$-dimensional Dirac tensor basis.

The one-loop renormalization factor in KM scheme 
is given in Eq.~\eqref{app:A:ZKM:one-loop:order}. 
At two-loop order,  we obtain
\begin{equation}
 (\mathcal Z_{\rm KM}^{(2)})^{\alpha\sigma}{}_{\rho\beta}(u,x)
 =\sum_{j=0,2,4}\left[
 \frac{Z_{j,2}(u,x)}{\epsilon^2}+\frac{Z_{j,1}(u,x)}{\epsilon}
 \right](W_j)^{\alpha\sigma}{}_{\rho\beta},
\label{app:eq:km-Z-expansion}
\end{equation}
where the Dirac tensor basis is extended to $\{W_0, W_2, W_4\}$.

The double-pole coefficients read
\begin{subequations}
\label{app:eq:km-Z-double-poles}
\begin{align}
Z_{4,2}(u,x)={}&
 -\frac{1}{128}C_F^2\Biggl\{\theta(x-u)\Biggl[\frac{u}{x}
 +\frac{\bar u}{x}\ln\bar u+\frac{u}{\bar x}\ln x\Biggr]
 +(u\to\bar u,x\to\bar x)\Biggr\},\\
Z_{2,2}(u,x)={}&
 \theta(x-u)\Biggl[C_F^2\Biggl\{\frac{u}{32x}
 +\frac{1}{16x\bar x}\Biggl[(x-u)\ln\Bigl(1-\frac{u}{x}\Bigr)
 +(2x-1)(u\ln x-\bar u\ln\bar u)\Biggr]
 \Biggr\} \nonumber\\
&\qquad-\frac{11u}{192x}C_FC_A+\frac{u}{48x}C_FT_Fn_f\Biggr]
 +(u\to\bar u,x\to\bar x), \\
Z_{0,2}(u,x)={}&
\Biggl[\theta(x-u)\Biggl\{C_F^2\Biggl[
 \frac{3}{8}f(u,x)+\frac{1}{4(x-u)}\ln\frac{(x-u)^2}{x\bar u}
 -\frac{1-x-u}{4x\bar x}\ln\frac{x-u}{\bar u}\Biggr]
 +\frac{11}{48}C_FC_Af(u,x) \nonumber\\
&\qquad-\frac{1}{12}C_FT_Fn_ff(u,x)\Biggr\}
 +(u\to\bar u,x\to\bar x)\Biggr]_{+,u}
 +40Z_{4,2}(u,x)-\frac{1}{32}C_F^2\delta(u-x).
\end{align}
\end{subequations}
where $f(u,x)$ is defined in \eqref{def:f:function}.

The single-pole coefficients are given by
\begin{subequations}
\label{app:eq:km-Z-single-poles}
\begin{align}
Z_{0,1}(u,x)={}&
 \Biggl\{\Biggl(\frac{3\pi^2-67}{144}C_FC_A+\frac{5}{36}C_FT_Fn_f\Biggr)
 \Biggl[\frac{\theta(x-u)}{x-u}\Biggr]_{+,u}
 +\theta(x-u)z_0(u,x)
 +\theta(\bar x-u)\widetilde z_0(u,x)  \nonumber\\
 &\qquad+(u\to\bar u,x\to\bar x)\Biggr\}+\Biggl[\Biggl(-\frac{3}{64}
 +\frac{\pi^2}{16}-\frac{3}{4}\zeta_3\Biggr)C_F^2+\Biggl(-\frac{17}{192}
 -\frac{11\pi^2}{144}+\frac{3}{8}\zeta_3\Biggr)C_FC_A
 \nonumber\\
&\qquad+\Biggl(\frac{1}{48}+\frac{\pi^2}{36}\Biggr)C_FT_Fn_f\Biggr]\delta(u-x), \\
Z_{j,1}(u,x)={}&
 \theta(x-u)z_j(u,x)+\theta(\bar x-u)\widetilde z_j(u,x)+(u\to\bar u,x\to\bar x),
 \qquad j=2,4.
\end{align}
\end{subequations}
The auxiliary functions $z_j(u,x)$ ($j=0,2,4$) are
\begin{subequations}
\label{app:eq:km-Z-auxiliary}
\begin{align}
z_4(u,x)={}&\frac{C_F^2}{256}\Biggl[
 \frac ux\ln(u\bar x)+\frac{\bar u}{\bar x}\ln(x\bar u)
 +\frac{u}{\bar x}\Biggl(1-\ln x\ln\frac{u^2}{x}\Biggr)
 +\frac{\bar u}{x}(1-\ln^2\bar u)\Biggr] \nonumber\\
&-\frac{C_FC_A}{512}\Biggl[
 \frac ux\bigl(2+\ln(u\bar x)\bigr)+\frac{\bar u}{\bar x}\ln(x\bar u)
 +\frac{u}{\bar x}(1+2\ln x)+\frac{\bar u}{x}(1+2\ln\bar u)\Biggr],\\
z_2(u,x)={}&-8z_4(u,x)+\frac{C_F}{64}\left(\frac ux-\frac{\bar u}{\bar x}\right)\mathcal H(u,x) 
 +\frac{C_F^2}{64}\Biggl\{
 2\left(\frac ux+\frac{\bar u}{\bar x}\right)
 \bigl[\operatorname{Li}_2(u)-\operatorname{Li}_2(x)\bigr] \nonumber\\
&\qquad+\frac ux\Biggl[
 2\ln^2\frac ux-4\ln\frac ux+\ln x\ln\frac{u^2}{x}
 -\ln\bar u(\ln\bar u+2\ln u)+2\ln\bar x\ln\frac{\bar u}{x}
 -\ln(x\bar x)-4-\frac{\pi^2}{3}\Biggr] \nonumber\\
&\qquad+\frac{\bar u}{\bar x}\Biggl[
 \ln^2\frac{\bar u}{x}-2\ln\bar u\ln x-\ln(x\bar u)-\frac{\pi^2}{3}\Biggr]
 -\frac{u}{\bar x}(2+5\ln x)-\frac{\bar u}{x}(2+5\ln\bar u)\Biggr\} \nonumber\\
&-\frac{u}{48x}C_FT_Fn_f\left(\ln\frac ux+\frac23\right)+\frac{C_FC_A}{64}\Biggl\{
 \left(\frac ux+\frac{\bar u}{\bar x}\right)
 \bigl[\operatorname{Li}_2(x)-\operatorname{Li}_2(u)\bigr] \nonumber\\
&\qquad+\frac ux\Biggl[
 \frac{25}{6}\ln\frac ux-\frac12\ln x\ln\frac{u^2}{x}
 +\frac12\ln^2\bar u-\ln\bar x\ln\frac{\bar u}{x}
 +\frac12\ln(x\bar x)+\frac{70}{9}-\frac{\pi^2}{6}\Biggr] \nonumber\\
&\qquad+\frac{\bar u}{\bar x}\Biggl[
 -\frac12\ln^2\frac{\bar u}{x}+\ln\bar u(\ln x-\ln u)
 +\frac12\ln(x\bar u)+\frac{\pi^2}{6}\Biggr]
 +\frac{u}{\bar x}(1+\ln x)+\frac{\bar u}{x}(1+\ln\bar u)\Biggr\} \\
z_0(u,x)={}&24z_4(u,x)
 -\frac{C_F}{16}\bigl[f(u,x)-f(\bar u,\bar x)\bigr]\mathcal H(u,x) \nonumber\\
&+\frac{C_F^2}{32}\Biggl\{
 -\bigl[f(u,x)+f(\bar u,\bar x)\bigr]
 \Biggl[4\operatorname{Li}_2(u)-4\operatorname{Li}_2(x)
 +2\ln\bar u(\ln\bar u-4\ln x)+\ln x(4\ln u+9)-\frac{2\pi^2}{3}\Biggr] \nonumber\\
&\qquad-2f(u,x)\Biggl[
 2\ln^2\frac ux-3\ln\frac ux-2\ln\frac{\bar u}{x}\ln\frac{u\bar u}{x\bar x}\Biggr]
 +\frac{\bar u}{x}\Biggl[
 2\ln^2\bar u-2\ln x\ln\frac{u^2}{x}+9\ln\frac{\bar u}{x}\Biggr]
 +\frac{3u}{x}\Biggr\} \nonumber\\
&+\frac{C_FC_A}{32}\Biggl\{
 \bigl[f(u,x)+f(\bar u,\bar x)\bigr]
 \Biggl[2\operatorname{Li}_2(u)-2\operatorname{Li}_2(x)
 +\ln^2\frac{\bar u}{x}+2\ln\bar u\ln\frac ux\Biggr] \nonumber\\
&\qquad-2f(u,x)\Biggl[
 \frac{11}{3}\ln\frac ux+\ln\frac{\bar u}{x}\ln\frac{u\bar u}{x\bar x}\Biggr]
 +\frac{\pi^2}{3}\left(\frac{u}{\bar x}-\frac{\bar u}{x}\right)
 +\frac{134-137u}{9x}\Biggr\} \nonumber\\
&+\frac{C_FT_Fn_f}{72}\Biggl[
 6f(u,x)\ln\frac ux-\frac{10-7u}{x}\Biggr].
\end{align}
\end{subequations}

and the corresponding conjugated auxiliary functions $\widetilde z_j(u,x)$ are
\begin{subequations}
\label{app:eq:km-Z-crossed}
\begin{align}
\widetilde z_4(u,x)={}&\frac{C_F(C_A-2C_F)}{512x\bar x}\left[u\bar x\ln\frac{u}{\bar x}
 +\bar u x\ln\frac{x}{\bar u}+1-u-x\right],
 \\
\widetilde z_2(u,x)={}&-\frac{C_F}{64x\bar x}\left[u\bar x\,\widetilde{\mathcal H}(u,x)
 -\bar u x\,\widetilde{\mathcal H}(\bar u,\bar x)\right]
 -12\widetilde z_4(u,x)+\frac{C_F(C_A-2C_F)}{128x\bar x}(u+x-1),
\\
\widetilde z_0(u,x)={}&\frac{C_F}{16}\left[f(u,x) \widetilde{\mathcal H}(u,x)
 -f(\bar u,\bar x) \widetilde{\mathcal H}(\bar u,\bar x)\right]
 +24\widetilde z_4(u,x).
\end{align}
\end{subequations}
In analogy with the organization of dilogarithmic terms in
Ref.~\cite{MikhailovRadyushkin1985}, we introduce the auxiliary
functions $\mathcal H(u,x)$ and $\widetilde{\mathcal H}(u,x)$:
\begin{subequations}
\label{app:eq:km-dilog-combinations}
\begin{align}
 \mathcal H(u,x)={}&
 (C_A-2C_F)\Biggl[\operatorname{Li}_2\!\left(1-\frac{u}{x}\right)
 +\operatorname{Li}_2\!\left(1-\frac{\bar x}{\bar u}\right)\Biggr]
 -2C_F\ln\frac ux\ln\left(1-\frac ux\right),
 \\
 \widetilde{\mathcal H}(u,x)={}&
 (C_A-2C_F)\Biggl[\operatorname{Li}_2\!\left(1-\frac{u}{x}\right)
 -\operatorname{Li}_2\!\left(1-\frac{\bar x}{\bar u}\right)
 -\operatorname{Li}_2(u)+\operatorname{Li}_2(\bar x)
 -\frac12\ln x\ln\frac{u^2}{x}
 +\frac12\ln\bar u\ln\frac{\bar x^2}{\bar u}\Biggr].
\end{align}
%
\end{subequations}

$z_0(u,x)$ and $\widetilde z_0(u,x)$ exhibit apparent singularities at the diagonal $u=x$. However, these nonintegrable contributions cancel upon combining all terms within each auxiliary function, leaving at most integrable logarithmic singularities; these functions therefore require no additional plus prescription. The explicit plus distribution in Eq.~\eqref{app:eq:km-Z-single-poles} is retained separately: in a convolution, it acts on a smooth test function by subtracting its value at $u=x$, thereby ensuring local integrability.

A technical subtlety associated with the second term in Eq.~\eqref{ZKM:two:loop:recursive:determination} deserves comment. 
When determining the two-loop single poles,  we must include the pole part of ${\cal Z}_{\rm KM}^{(1)}(u,y)$ multiplied by the $\mathcal O(\epsilon^0)$ piece of $\Phi_{\rm B}^{(1)}(y,x)$,
as well as the product of their pole parts multiplied by the $\mathcal O(\epsilon)$ terms
arising from the following contraction of two basis Dirac tensors:
\begin{equation}
 (W_2)^{\lambda\sigma}{}_{\rho\eta}
 (W_2)^{\alpha\eta}{}_{\lambda\beta}
 =2d(d-1)(W_0)^{\alpha\sigma}{}_{\rho\beta}
 -4(d-2)(W_2)^{\alpha\sigma}{}_{\rho\beta}
 +(W_4)^{\alpha\sigma}{}_{\rho\beta}.
\label{app:B:eq:W-projection}
\end{equation}
where $d=4-2\epsilon$.

Given the renormalization constant ${\cal Z}_{\rm KM}$ up to a fixed order in $\alpha_s$, the corresponding ERBL evolution kernel in the KM scheme is obtained by differentiating with respect to $\ln \mu^2$:
\begin{equation}
 \left(\mathbb V_{\rm KM}\right)^{\alpha\sigma}{}_{\rho\beta}(u,x)
 =\lim_{\epsilon\to0}\int_0^1dy\,
 \left[\mu^2\frac{d}{d\mu^2}
 (\mathcal Z_{\rm KM})^{\lambda\sigma}{}_{\rho\eta}(u,y)\right]
 (\mathcal Z_{\rm KM}^{-1})^{\alpha\eta}{}_{\lambda\beta}(y,x).
 \label{app:eq:km-Z-evolution}
\end{equation}

Here the inverse renormalization factor appearing in Eq.~\eqref{app:eq:km-Z-evolution} is defined through momentum-fraction convolution and spinor-index contraction:
\begin{equation}
 \int_0^1dy\,
 (\mathcal Z_{\rm KM})^{\lambda\sigma}{}_{\rho\eta}(u,y)
 (\mathcal Z_{\rm KM}^{-1})^{\alpha\eta}{}_{\lambda\beta}(y,x)
 =\delta(u-x)\delta^\alpha{}_{\rho}\delta^\sigma{}_{\beta},
\label{app:eq:km-Z-inverse-definition}
\end{equation}
with the reversed product yielding the same identity kernel.

The perturbative expansion of $\mathcal Z_{\rm KM}^{-1}$ through two loops reads
\begin{equation}
\begin{aligned}
 (\mathcal Z_{\rm KM}^{-1})^{\alpha\sigma}{}_{\rho\beta}(u,x)
 ={}&\delta(u-x)(W_0)^{\alpha\sigma}{}_{\rho\beta}
 -\frac{\alpha_s}{\pi}
 (\mathcal Z_{\rm KM}^{(1)})^{\alpha\sigma}{}_{\rho\beta}(u,x)
 \\
 &+\left(\frac{\alpha_s}{\pi}\right)^2\Biggl[
 \int_0^1dy\,
 (\mathcal Z_{\rm KM}^{(1)})^{\lambda\sigma}{}_{\rho\eta}(u,y)
 (\mathcal Z_{\rm KM}^{(1)})^{\alpha\eta}{}_{\lambda\beta}(y,x)
 -(\mathcal Z_{\rm KM}^{(2)})^{\alpha\sigma}{}_{\rho\beta}(u,x)
 \Biggr]
 +\mathcal O(\alpha_s^3).
\end{aligned}
 \label{app:eq:km-Z-inverse-expansion}
\end{equation}
In evaluating products of the $W$ tensors, one must work in $d$ dimensions and retain $\mathcal O(\epsilon)$ terms, which combine with the ultraviolet poles to produce a finite evolution kernel. Consequently, projecting the inverse kernel onto the Dirac basis can generate terms that are regular in $\epsilon$, even when the coefficients of $\mathcal Z_{\rm KM}(u,x)$ contain only poles~\cite{KraenklManashov2011}.

Using
$\mu^2\,d(\alpha_s/\pi)/d\mu^2=-\epsilon\,\alpha_s/\pi-\frac{\beta_0}{4}(\alpha_s/\pi)^2
+\mathcal O(\alpha_s^3)$
at fixed bare coupling, with $\beta_0=(11N_c-2n_f)/3$, and Eq.~\eqref{app:A:ZKM:one-loop:order},
the one-loop evolution kernel is
\begin{equation}
\begin{aligned}
 \left(\mathbb V_{\rm KM}\right)^{\alpha\sigma}{}_{\rho\beta}(u,x)={}&
 \frac{\alpha_s}{\pi}\Biggl\{
 \frac{C_F}{2}\bigl[\theta(x-u)f(u,x)
       +\theta(u-x)f(\bar u,\bar x)\bigr]_{+,u}
 (W_0)^{\alpha\sigma}{}_{\rho\beta}
 \\
 &-\frac{C_F}{8}\left[\theta(x-u)\frac ux
       +\theta(u-x)\frac{\bar u}{\bar x}\right]
 (W_2)^{\alpha\sigma}{}_{\rho\beta}\Biggr\}
 +\mathcal O(\alpha_s^2).
\end{aligned}
 \label{app:eq:km-evolution-one-loop}
\end{equation}
After renormalization, we contract the external spinor indices with
the four-dimensional leading-twist pion projector:
\begin{equation}
 \mathbb P_4 {\mathbb V}_{\rm KM}\equiv\frac{1}{4n\cdot p}
 (\!\not\!n\gamma_5)^\rho{}_\sigma
 (\mathbb{V}_{\rm KM})^{\alpha\sigma}{}_{\rho\beta}(u,x;\alpha_s)
 (\gamma_5\!\not\!p)^\beta{}_\alpha
 =
 V_{\pi,\rm KM}(u,x;\alpha_s),
 \label{app:eq:km-projection}
\end{equation}
which admits a perturbative expansion:
\begin{equation}
 V_{\pi,\mathrm{KM}}(u,x;\alpha_s) = 
 \frac{\alpha_s}{\pi}\, V_{\pi,\mathrm{KM}}^{(0)}(u,x) +
 \left(\frac{\alpha_s}{\pi}\right)^{\!2} V_{\pi,\mathrm{KM}}^{(1)}(u,x) + \mathcal{O}\!\left(\alpha_s^3\right).
\end{equation}

Under this projection, $W_0$ contributes with unit weight and the
$W_2$ term vanishes.
Evaluating the Dirac
contractions in $d$ dimensions before taking the four-dimensional pion
projection, we obtain
\begin{subequations}
\begin{align}
& V_{\pi,\mathrm{KM}}^{(0)}(u,x)
 = \frac{C_F}{2}
 \left[\theta(x-u)f(u,x)
       +\theta(u-x)f(\bar u,\bar x)\right]_{+,u},
\label{app:eq:pion-evolution-one-loop}
\\
 &V_{\pi,\mathrm{KM}}^{(1)}(u,x) = -2 
 \bigl[Z_{0,1}(u,x)-24Z_{4,1}(u,x)+28Z_{4,2}(u,x)\bigr].
\end{align}
\end{subequations}
The one-loop KM-scheme expression coincides exactly with the standard one-loop ERBL
kernel~\cite{EfremovRadyushkin1980,Lepage:1979zb},
whereas the two-loop KM expression obtained here differs from the standard two-loop ERBL kernel
in the $\overline{\mathrm{MS}}$ scheme~\cite{DittesRadyushkin1984,Sarmadi1984,MikhailovRadyushkin1985}.

\section{\texorpdfstring{Conversion from KM to the $\overline{\mathrm{MS}}$ scheme}{Finite conversion to the MSbar scheme}}
\label{app:km-ms-conversion}

With the hard-scattering kernel available through NNLO in the KM scheme, a phenomenological analysis of the $\gamma^*\gamma^*\to\pi^0$ transition form factor requires the pion DA in the same scheme. Since all existing lattice QCD determinations are given in the $\overline{\rm MS}$ scheme, we convert our KM scheme result to $\overline{\rm MS}$ for self consistency. 
An analogous finite conversion of flavor-nonsinglet axial-vector light-ray operators from Larin's scheme to the conventional $\overline{\rm MS}$ was derived in Ref.~\cite{Braun:2021AxialEvolution}. Here we project the KM renormalization factor in $d$ dimensions, convolve with the inverse $\overline{\rm MS}$ factor, and take $\epsilon\to0$. Finite terms arise from $\epsilon$-suppressed Dirac projections multiplying UV poles.

\subsection{Conversion of the pion DA from the KM to the $\overline{\rm MS}$ scheme}

The four-dimensional pion-projected distribution amplitudes in the KM and $\overline{\rm MS}$ schemes are related by
\begin{equation}
 \Phi_{\pi,\mathrm{KM}}(u;\mu)
 =\mathcal R(u,x)\mathop{\otimes}_{x}
 \Phi_{\pi,\overline{\mathrm{MS}}}(x;\mu),
\label{app:eq:da-finite-conversion}
\end{equation}
where $\mathop{\otimes}_x$ denotes the convolution over $x\in[0,1]$.
The conversion kernel $\mathcal R(u,x)$ is defined as
\begin{equation}
\mathcal R(u,x) =\lim_{\epsilon\to0}\bigl[
 (\mathbb P_d\mathcal Z_{\rm KM})(u,y)
 \mathop{\otimes}_{y}Z_{\overline{\rm MS}}^{-1}(y,x)\bigr].
 \label{app:eq:conversion:function:def}
 \end{equation}
Here $\mathcal Z_{\rm KM}$ denotes the renormalization factor of the light-ray operator in the KM scheme, defined in Eq.~\eqref{app:B:eq:km-da-renormalization}, whereas $Z_{\overline{\rm MS}}$ represents the corresponding renormalization factor in the $\overline{\rm MS}$ scheme. The conversion kernel admits a perturbative expansion,
\begin{equation}
 \mathcal R(u,x) =\delta(u-x)+\frac{\alpha_s}{\pi}R^{(1)}(u,x)
 +\left(\frac{\alpha_s}{\pi}\right)^{\!2}R^{(2)}(u,x)
 +\mathcal O\!\left(\alpha_s^3\right).
\label{Conversion:kernel:alphas:expansion}
\end{equation}

The projection operator $\mathbb P_d$ in Eq.~\eqref{app:eq:conversion:function:def} extends Eq.~\eqref{app:eq:km-projection} to $d$ dimensions within the naive dimensional regularization (NDR) prescription, 
mapping the basis Dirac tensors onto a set of $d$-dependent coefficients:
\begin{equation}
 \mathbb P_d[W_0,W_2,W_4]
 =\bigl[
 1,\,
 -(d-1)(d-4),\,
 (d-1)(d-2)(d-3)(d-8)
 \bigr].
\label{app:eq:km-target-projection}
\end{equation}

Applying the $d$-dimensional projection operator to the KM renormalization factor through two loops yields
\begin{equation}
\begin{aligned}
 (\mathbb P_d\mathcal Z_{\rm KM})(u,x)
 &=\delta(u-x)+\frac{\alpha_s}{\pi}\Biggl\{
 -\frac{C_F}{2\epsilon}
 \bigl[\theta(x-u)f(u,x)+(u\to\bar u,x\to\bar x)\bigr]_+\\
 &\qquad+\left(\frac{3C_F}{4}-\frac{C_F}{2}\epsilon\right)
 \left[\theta(x-u)\frac{u}{x}+(u\to\bar u,x\to\bar x)\right]
 \Biggr\}\\
 &+\left(\frac{\alpha_s}{\pi}\right)^2\Biggl[
 \frac{Z_{0,2}(u,x)-24Z_{4,2}(u,x)}{\epsilon^2}\\
 &\qquad+\frac{Z_{0,1}(u,x)-24Z_{4,1}(u,x)+6Z_{2,2}(u,x)+76Z_{4,2}(u,x)}{\epsilon}\\
 &\qquad-4Z_{2,2}(u,x)-52Z_{4,2}(u,x)+6Z_{2,1}(u,x)+76Z_{4,1}(u,x)+O(\epsilon)
 \Biggr]+O(\alpha_s^3).
\end{aligned}
 \label{app:eq:km-projected-two-loop}
\end{equation}
where $f(u,x)$ is defined in Eq.~\eqref{def:f:function}, and the functions $Z_{j,2}$ and $Z_{j,1}$ are introduced in Eq.~\eqref{app:eq:km-Z-expansion}. 

Conversely, the pion distribution amplitude in the $\overline{\rm MS}$ scheme satisfies the ERBL evolution equation
\begin{equation}
 \mu^2\frac{d}{d\mu^2}\Phi_\pi(x,\mu)
 = V_{\overline{\rm MS}}(x,u) \mathop{\otimes}_{u} \Phi_\pi(u,\mu),
\end{equation}
with the evolution kernel known through two loops~\cite{DittesRadyushkin1984,Sarmadi1984,MikhailovRadyushkin1985}:
\begin{equation}
 V_{\overline{\rm MS}}(u,x) = \frac{\alpha_s}{\pi}\, V^{(0)}(u,x) +
 \left(\frac{\alpha_s}{\pi}\right)^{\!2} V^{(1)}(u,x) + \mathcal{O}\!\left(\alpha_s^3\right).
\label{Expansion:ERBL:kernel:two:loop}
\end{equation}

The $\overline{\rm MS}$ renormalization factor entering Eq.~\eqref{app:eq:conversion:function:def} can be reconstructed from the evolution kernels $V^{(0)}$ and $V^{(1)}$ as
\begin{equation}
\begin{aligned}
 Z_{\overline{\rm MS}}(u,x)
 ={}&\delta(u-x)
 -\frac{\alpha_s}{\pi}\frac{V^{(0)}(u,x)}{\epsilon}
\\
 &+\left(\frac{\alpha_s}{\pi}\right)^{\!2}
 \Biggl\{
 \frac{1}{2\epsilon^2}
 \left[
 V^{(0)}(u,y)\mathop{\otimes}_{y}V^{(0)}(y,x)
 +\frac{\beta_0}{4}V^{(0)}(u,x)
 \right]
 -\frac{V^{(1)}(u,x)}{2\epsilon}
 \Biggr\}
 +\mathcal O(\alpha_s^3).
\end{aligned}
\label{app:eq:ms-counterterm}
\end{equation}

Substituting Eqs.~\eqref{app:eq:km-projected-two-loop} and~\eqref{app:eq:ms-counterterm} into Eq.~\eqref{app:eq:conversion:function:def}, we obtain the conversion kernel through two loops.
In addition to the finite $\mathcal O(\epsilon^0)$ terms in the projected KM result of Eq.~\eqref{app:eq:km-projected-two-loop}, its one-loop $\mathcal O(\epsilon)$ term must also be retained, since it multiplies the  single pole in $Z_{\overline{\rm MS}}^{-1}(y,x)$ and thereby contributes to the finite two-loop coefficient.
Organized according to the expansion in Eq.~\eqref{Conversion:kernel:alphas:expansion}, the one-loop and two-loop conversion kernels read
\begin{subequations}
\begin{align}
 R^{(1)}(u,x)&=\frac{3C_F}{4}\theta(x-u)\frac{u}{x}+(u\to\bar u,\,x\to\bar x),
\label{app:eq:km-R1}
 \\
 R^{(2)}(u,x)&=6Z_{2,1}(u,x)+76Z_{4,1}(u,x)
 +\Biggl\{\theta(x-u)\Biggl[
 \Biggl(\frac{11}{48}C_FC_A-\frac{1}{12}C_FT_Fn_f\Biggr)\frac{u}{x}\nonumber\\
 &\qquad+\frac{5}{32}C_F^2\Biggl(\frac{u}{x}+
 \frac{\bar u}{x}\ln\bar u+\frac{u}{\bar x}\ln x\Biggr)
 \Biggr]+(u\to\bar u,x\to\bar x)\Biggr\}.
\label{app:eq:km-R2} 
\end{align}
 \label{app:eq:km-r1-r2}
\end{subequations}

As a by-product of this analysis, we are now in a position to relate the ERBL kernels in the KM scheme to those in the $\overline{\rm MS}$ scheme, order by order in $\alpha_s$.
Differentiating Eq.~\eqref{app:eq:da-finite-conversion} with respect to $\ln\mu^2$ yields
\begin{equation}
 V_{\pi,\mathrm{KM}}(u,x;\alpha_s)
 =\left[\mu^2\frac{d}{d\mu^2}\mathcal R(u,y)\right]
 \mathop{\otimes}_{y}\mathcal R^{-1}(y,x)
 +\mathcal R(u,y)\mathop{\otimes}_{y}
 V_{\pi,\overline{\mathrm{MS}}}(y,z;\alpha_s)
 \mathop{\otimes}_{z}\mathcal R^{-1}(z,x),
 \label{app:eq:evolution-finite-conversion}
\end{equation}
where $\mathcal R^{-1}$ denotes the convolution inverse of $\mathcal R$.

The scale dependence of $\mathcal R$ enters solely through $\alpha_s(\mu)$.
Employing the four-dimensional running-coupling relation
$\mu^2 d(\alpha_s/\pi)/d\mu^2
=-\frac{\beta_0}{4}(\alpha_s/\pi)^2+\mathcal O(\alpha_s^3)$, in Eq.~\eqref{app:eq:evolution-finite-conversion},
we find that the two ERBL kernels coincide at one loop,
while the scheme dependence first emerges at two-loop order:
\begin{equation}
\begin{aligned}
 V^{(1)}_{\pi,\mathrm{KM}}(u,x)
 -V^{(1)}_{\pi,\overline{\mathrm{MS}}}(u,x)&=  
 \int_0^1\!\dd y\,\Bigl[R^{(1)}(u,y)\,V^{(0)}(y,x)
                 -V^{(0)}(u,y)\,R^{(1)}(y,x)\Bigr]
 -\frac{\beta_0}{4}R^{(1)}(u,x) 
\\
&=-\frac{\beta_0}{4}R^{(1)}(u,x),
\end{aligned}
\label{app:eq:evolution-conversion-expansion}
\end{equation}
where $V^{(0)}(u,x)$ is the common one-loop coefficient of the
ERBL kernel defined in Eq.~\eqref{Expansion:ERBL:kernel:two:loop},
and $R^{(1)}(u,x)$ denotes the one-loop finite conversion kernel given in
Eq.~\eqref{app:eq:km-r1-r2}.
The integral in Eq.~\eqref{app:eq:evolution-conversion-expansion} constitutes the
convolution commutator of $R^{(1)}$ and $V^{(0)}$, which vanishes identically
since both kernels are diagonal in the Gegenbauer basis $\psi_n$ defined in
Eq.~\eqref{eq:pheno-gegenbauer}.
The difference therefore reduces to the term proportional to
$-\beta_0 R^{(1)}/4$, yielding the coefficient $-9/4\, R^{(1)}$ for $N_c=n_f=3$.
Thus, the two-loop evolution-kernel difference is entirely determined by the
one-loop finite conversion coefficient $R^{(1)}$, whereas the coefficient $R^{(2)}$
first enters the evolution kernel conversion at three loops.

\subsection{Conversion of the hard-scattering kernel from the KM to the $\overline{\rm MS}$ scheme}
 
Since the physical form factor $F = {\mathcal T}_H \otimes \Phi$ must be invariant under the choice of renormalization scheme, the finite DA conversion of Eq.~\eqref{app:eq:da-finite-conversion} necessarily induces a compensating transformation of the hard-scattering kernel,
\begin{equation}
{\mathcal T}_{H,\overline{\rm MS}}(x,\omega;\mu)
 = {\mathcal T}_{H, \rm KM}(u,\omega;\mu)
 \mathop{\otimes}_{u} \mathcal R(u,x).
\label{app:eq:km-finite-map}
\end{equation}
Expanding the conversion factor $\mathcal R$ through order $\alpha_s^2$, as in Eq.~\eqref{Conversion:kernel:alphas:expansion}, we find that the tree-level hard-scattering coefficients are identical in both schemes, while the one- and two-loop $\overline{\rm MS}$ kernels are obtained from their KM counterparts via
\begin{subequations}
\begin{align}
 T_{H,\overline{\rm MS}}^{(1)}(x,\omega,\mu)
 &=T_{H,\rm KM}^{(1)}(x,\omega,\mu)
 +T_H^{(0)}(u,\omega)\mathop{\otimes}_{u} R^{(1)}(u,x),
\label{app:eq:one:loop:hard-scheme-shift}
\\
 T_{H,\overline{\rm MS}}^{(2)}(x,\omega,\mu)
 &=T_{H,\rm KM}^{(2)}(x,\omega,\mu)
 +T_{H,\rm KM}^{(1)}(u,\omega,\mu)\mathop{\otimes}_{u} R^{(1)}(u,x)
 +T_H^{(0)}(u,\omega)\mathop{\otimes}_{u} R^{(2)}(u,x).
\label{app:eq:two:loop:hard-scheme-shift}
\end{align}
\end{subequations}

Combining the tree-level kernel $T_H^{(0)}$ given in Eq.~\eqref{eq:tree-kernel} with the one-loop finite conversion kernel $R^{(1)}$ of Eq.~\eqref{app:eq:km-R1}, and employing the one-loop scheme-shift relation of Eq.~\eqref{app:eq:one:loop:hard-scheme-shift}, we readily reproduce the one-loop conversion coefficient for the hard-scattering kernel quoted in Eq.~\eqref{eq:nlo-msbar-result}.

Combining the one-loop hard-scattering kernel of Eq.~\eqref{app:eq:km-one-loop-kernel} with the two-loop finite conversion kernel $R^{(2)}$ of Eq.~\eqref{app:eq:km-R2}, and employing the two-loop scheme-shift relation of Eq.~\eqref{app:eq:two:loop:hard-scheme-shift}, we obtain the two-loop conversion coefficient for the hard-scattering kernel:
\begin{equation}
T_{H,\overline{\rm MS}}^{(2)}(x,\omega,\mu)-T_{H,\rm KM}^{(2)}(x,\omega,\mu)
=\frac{1}{24\omega x\bar x}
\bigl[\mathcal K(x;\omega,\lambda)+\mathcal K(\bar x;\omega,\lambda)-\mathcal K(1;\omega,\lambda)\bigr],
\label{app:eq:hard-scheme-difference}
\end{equation}
where
\begin{equation}
\begin{aligned}
\mathcal K(x;\omega,\lambda)={}&
\frac{x}{3\omega}
\Bigl[(5-19\omega)G_{0,0,v}(x)-3G_{0,1,v}(x)\Bigr]
+\frac{2(2x-1-\omega)}{\omega}G_{0,v,v}(x)
\\[2pt]
&-\frac1\omega
\Bigl\{2x\bigl[(1-\omega)(\lambda-\ell)+5-\omega\bigr]
-\frac{15}{4}(1+\omega)\Bigr\}G_{0,v}(x)
\\[2pt]
&+(x-v)\Bigl[
4G_{v,0,v}(x)-G_{v,0,\bar v}(x)
+\frac43[G_v(x)]^3-(2\lambda+5)[G_v(x)]^2
-\Bigl(\lambda+\frac{7\ell^2-25}{4}\Bigr)G_v(x)
\Bigr]
\\[2pt]
&-\bigl(\omega\to-\omega,\;\ell\to-\ell,\;
v\leftrightarrow\bar v\bigr),
\end{aligned}
\label{app:eq:hard-scheme-global}
\end{equation}
with $v=(1+\omega)/(2\omega)$, $\bar v=1-v$,$\ell\equiv\ln\!\frac{1+\omega}{1-\omega}$, and
$\lambda=\ln[\mu^4/(Q_1^2Q_2^2)]=2L_{\overline{Q}}-\ln(1-\omega^2)$.
Here we adopt the compact notation $G_{a_1,\ldots,a_n}(x)\equiv G(a_1,\ldots,a_n;x)$, where the generalized polylogarithms (GPLs) are defined recursively by
\begin{equation}
G(a_1,\ldots,a_n;x)
=\int_0^x\!\dd t\,\frac{G(a_2,\ldots,a_n;t)}{t-a_1}.
\end{equation}
where $G(;x)=1$. The simultaneous replacement in the last line of Eq.~\eqref{app:eq:hard-scheme-global} acts on the entire preceding right-hand side, with $x$ and $\lambda$ held fixed.
The arguments $\omega$ and $\lambda$ are displayed explicitly to emphasize their role as the physical parameters governing the kernel's structure.
The endpoint $\mathcal K(1;\omega,\lambda)$ is finite, and all functions are real for
$0<|\omega|<1$; the result for the opposite ordering of photon virtualities follows under $\omega\rightarrow -\omega$.

\section{\texorpdfstring{Convolution integrals and numerical coefficients in the $\overline{\mathrm{MS}}$ scheme}{Convolutions and numerical coefficients in the MSbar scheme}}
\label{app:msbar-results}

In this section, we present the analytical expressions for the convolution of the asymptotic DA with the hard-scattering kernel at various perturbative orders, for a generic asymmetry parameter $\omega$. For the Gegenbauer moments $a_n$ ($n\ge 2$), we provide numerical results for the expansion coefficients at $\omega=1/4,\,1/2,\,3/4$, while analytic expressions are given for $\omega=1$.

\subsection{Convolution of asymptotic DA with coefficient function through NNLO}

As is evident from Eq.~\eqref{eq:pheno-master}, the pQCD prediction for 
the $\gamma^*\gamma^*\to \pi^0$ TFF is expressed in terms of the Gegenbauer expansion of the pion DA, 
with the individual contribution from each Gegenbauer moment encapsulated by
\begin{equation}
c_n^{(k)}(\overline{Q}^2,\omega)
 =\int_0^1\dd x\,\psi_n(x)\,T_H^{(k)}(x,\overline{Q}^2,\omega).
\label{c_n_k:convolution}
\end{equation}

It is particularly interesting to isolate the contribution from the asymptotic pion DA, $\Phi_{\rm as}(u)=6u(1-u)$, which corresponds to the $n=0$ term in Eq.~\eqref{c_n_k:convolution}.

First, we convolute the one-loop $\overline{\mathrm{MS}}$ hard-scattering kernel of Eq.~\eqref{eq:nlo-msbar-result} with the asymptotic pion DA, and obtain
\begin{equation}
 c_0^{(1)}(\omega)
 =\int_0^1\!\dd x\,\psi_{0}(x)\,T_{H,\overline{\rm MS}}^{(1)}(x,\omega)
 =\frac{(1-\omega^2)(\ell^3+15\ell)-30\omega}{6\omega^3},
\label{app:eq:msbar-asym-one-loop}
\end{equation}
where $\ell\equiv\ln\!\frac{1+\omega}{1-\omega}$, and the factorization-scale logarithm cancels identically upon convolution with the asymptotic DA at one loop.

Proceeding to the convolution of the two-loop $\overline{\mathrm{MS}}$ hard-scattering kernel with the asymptotic pion DA, we obtain
\begin{align}
c_0^{(2)}(\omega,\mu) &
 =\int_0^1\!\dd u\,\psi_{0}(u)\,T_{H,\overline{\rm MS}}^{(2)}(u,\omega,\mu)
 \nonumber\\
={}&-\frac{1}{48\omega^3}\Biggl\{
4\omega+[7\ell(\omega^2-1)+3\omega]I_{-,+}^2
-20(\omega^2-1)I_{-,+}I_{-,+,+}
\nonumber \\
&\quad+\bigl[8\lambda\ell^2(\omega^2-1)+70\lambda\omega^2
-\ell^2(21\omega^2-18)-35\ell\omega+329\omega^2\bigr]I_{-,+}
\label{app:eq:msbar-asym-compact}
\\
&\quad-\bigl[16\lambda[\ell(\omega^2-1)-\omega]
-2\ell(76\omega^2-75)-165\omega\bigr]I_{-,+,+}
-6(55\omega^2-57)I_{-,+,+,+}
\nonumber \\
&\quad-[4\ell^2(\omega^2-1)+35\omega^2]I_{-,-,+}
-18[\ell(\omega^2-1)+\omega]I_{-,-,+,+}
+38(\omega^2-1)(I_{-,+,-,+,+}+3I_{-,-,+,+,+})
\nonumber \\
&\quad-\frac{\ell}{30}\Bigl[
6\ell^4(\omega^2-1)-20\ell^3\omega
+5\ell^2[16\lambda\omega^2+94-69\omega^2]
+15\ell\omega(70\lambda+329)-60(\omega^2-1)\Bigr]\Biggr\}.
\nonumber
\end{align}
For simplicity, we have suppressed the common argument $\omega$ in the $I_{a,b,\dots}$ functions.

The functions $I_{a,b,\dots}(\omega)$ with indices $a,b\in\{+,-\}$ appearing in Eq.~\eqref{app:eq:msbar-asym-compact} are defined iteratively. In general, the resulting polylogarithmic structures can be reduced to a single family of iterated integrals constructed from an even and an odd kernel, labeled $+$ and $-$, respectively:
\begin{equation}
 I_{a,b}(\omega)
 =\int_0^\omega\!\dd t\,g_a(t)\,I_{b}(t),\qquad 
 g_{+}(t)=\frac{2}{1-t^2},\quad  
 g_{-}(t)=\frac{2}{t(1-t^2)}.
\label{app:eq:convolution-integrals}
\end{equation}
The recursion is initiated at the first rung by
\begin{equation}
I_+(\omega)=\int_0^\omega\!\frac{2\,\dd t}{1-t^2}=\ln\!\left(\frac{1+\omega}{1-\omega}\right)\equiv\ell.
\end{equation}
Since every index sequence appearing in Eq.~\eqref{app:eq:msbar-asym-compact} terminates in $+$, the corresponding integrals are free of divergences at the lower integration endpoint. Furthermore, these kernels can be expressed as linear combinations of the standard harmonic polylogarithm kernels, and therefore do not introduce any new class of special functions.

\subsection{Coefficients of Gegenbauer projections}
\label{app:gegenbauer-coefficients}

To go beyond the asymptotic pion DA approximation, we incorporate higher-order Gegenbauer moments with $n=2,4,6$. The pQCD contribution to the $\gamma^*\gamma^*\to \pi^0$ TFF, as given in Eq.~\eqref{eq:pheno-moment-logs}, decomposes as
\begin{equation}
 \sum_{k=0}^2\left(\frac{\alpha_s}{\pi}\right)^k c_n^{(k)}
 =c_n^{(0)}+\frac{\alpha_s}{\pi}\bigl(d_{n,0}+d_{n,1}L_{\overline{Q}}\bigr)
 +\left(\frac{\alpha_s}{\pi}\right)^2
 \bigl(f_{n,2}L_{\overline{Q}}^2+f_{n,1}L_{\overline{Q}}+f_{n,0}\bigr),
 \label{app:eq:gegenbauer-coefficient-logs}
\end{equation}
where the coefficients $c_n^{(k)}$ are determined by the convolutions defined in Eq.~\eqref{c_n_k:convolution}.

Tables~\ref{tab:app-moment-quarter}--\ref{tab:app-moment-three-quarter} summarize the coefficients appearing in Eq.~\eqref{app:eq:gegenbauer-coefficient-logs} for the first four even Gegenbauer moments, evaluated at $\omega=\pm0.25$, $0.5$, and $0.75$, respectively.

\begin{table}[!htbp]
\caption{Various expansion coefficients appearing in Eq.~\eqref{app:eq:gegenbauer-coefficient-logs}, evaluated at $\omega=\pm0.25$.}
\label{tab:app-moment-quarter}
\centering
\setlength{\tabcolsep}{10pt}
\begin{tabular}{c rrr rrr}
\hline\hline
 & $c_n^{(0)}$ & $d_{n,0}$ & $d_{n,1}$
 & $f_{n,2}$ & $f_{n,1}$ & $f_{n,0}$\\
\hline
$a_0$ & 2.0257 & -2.0432 & 0 & 0 & -4.5887 & -7.3494\\
$a_2$ & 0.044723 & 0.019363 & 0.062115 & 0.1130 & 0.2261 & -0.0130\\
$a_4$ & 0.00087384 & 0.0017201 & 0.0017671 & 0.003775 & 0.011462 & 0.006489\\
$a_6$ & 0.000016187 & 0.000052174 & 0.000039582 & 0.0000929 & 0.0003343 & 0.0002642\\
\hline\hline
\end{tabular}
\end{table}

\begin{table}[!htbp]
\caption{Various expansion coefficients appearing in Eq.~\eqref{app:eq:gegenbauer-coefficient-logs}, 
evaluated at $\omega=\pm0.5$.}
\label{tab:app-moment-half}
\centering
\setlength{\tabcolsep}{15pt}
\begin{tabular}{c rrr rrr}
\hline\hline
 & $c_n^{(0)}$ & $d_{n,0}$ & $d_{n,1}$
 & $f_{n,2}$ & $f_{n,1}$ & $f_{n,0}$\\
\hline
$a_0$ & 2.1125 & -2.1948 & 0 & 0 & -4.8997 & -7.9934\\
$a_2$ & 0.20595 & 0.09998 & 0.28604 & 0.5204 & 1.0881 & -0.0017\\
$a_4$ & 0.017854 & 0.036994 & 0.036104 & 0.0771 & 0.2428 & 0.1479\\
$a_6$ & 0.0014694 & 0.0049442 & 0.0035931 & 0.0084 & 0.0314 & 0.0261\\
\hline\hline
\end{tabular}
\end{table}

\begin{table}[!htbp]
\caption{Various expansion coefficients appearing in Eq.~\eqref{app:eq:gegenbauer-coefficient-logs}, 
evaluated at $\omega=\pm0.75$.}
\label{tab:app-moment-three-quarter}
\centering
\setlength{\tabcolsep}{16pt}
\begin{tabular}{c rrr rrr}
\hline\hline
 & $c_n^{(0)}$ & $d_{n,0}$ & $d_{n,1}$
 & $f_{n,2}$ & $f_{n,1}$ & $f_{n,0}$\\
\hline
$a_0$ & 2.3064 & -2.5704 & 0 & 0 & -5.6676 & -9.6094\\
$a_2$ & 0.62528 & 0.36764 & 0.86845 & 1.5801 & 3.5951 & 0.3776\\
$a_4$ & 0.15258 & 0.34944 & 0.30856 & 0.6591 & 2.2323 & 1.5624\\
$a_6$ & 0.035484 & 0.13024 & 0.086767 & 0.2037 & 0.8120 & 0.7488\\
\hline\hline
\end{tabular}
\end{table}

Finally, we present the analytical expressions for $c_n^{(k)}$ at $\omega=1$, corresponding to the kinematic configuration $Q_2^2=0$ and $Q_1^2=2\overline{Q}^2$, such that $\ln(\mu^2/Q_1^2)=L_{\overline{Q}}-\ln2$.
Upon setting $N_c=3$ and $n_f=3$, the two-loop projections multiplying the Gegenbauer moments $a_2$, $a_4$, and $a_6$ evaluate to
\begin{subequations}
\label{app:eq:single-virtual-moments}
\begin{align}
 c_2^{(2)}(1)
 ={}&\frac{3275}{432}(L_{\overline{Q}}-\ln2)^2
 +\left(\frac{125815}{2592}-\frac{215\pi^2}{108}
 -\frac{4}{3}\zeta_3\right)(L_{\overline{Q}}-\ln2)
\nonumber \\
 &+\frac{1469575}{15552}-\frac{6151\pi^2}{1296}
 -\frac{1109}{36}\zeta_3-\frac{\pi^4}{40},
\\[3pt]
 c_4^{(2)}(1)
 ={}&\frac{69979}{5400}(L_{\overline{Q}}-\ln2)^2
 +\left(\frac{14942851}{162000}-\frac{1309\pi^2}{540}
 -\frac{4}{3}\zeta_3\right)(L_{\overline{Q}}-\ln2)
\nonumber\\
 &+\frac{93704273}{486000}-\frac{423983\pi^2}{64800}
 -\frac{1933}{45}\zeta_3-\frac{\pi^4}{40},
\\[3pt]
 c_6^{(2)}(1)
 ={}&\frac{506311}{29400}(L_{\overline{Q}}-\ln2)^2
 +\left(\frac{39004400063}{296352000}-\frac{569\pi^2}{210}
 -\frac{4}{3}\zeta_3\right)(L_{\overline{Q}}-\ln2)
\nonumber\\
 &+\frac{144163045556881}{497871360000}
 -\frac{11215051\pi^2}{1411200}
 -\frac{1788}{35}\zeta_3-\frac{\pi^4}{40}.
\end{align}
\end{subequations}

\bibliographystyle{apsrev4-2}
\bibliography{referencelib}

\end{document}